\documentclass[a4paper,11pt]{article}
\usepackage{a4wide}
\usepackage{amsmath}
\usepackage{subcaption}
\usepackage{cite}
\usepackage[normalem]{ulem}
\usepackage{amssymb}
\usepackage{epsf}
\usepackage{amsfonts}
\usepackage{graphicx}
\usepackage{tikz}
\usepackage{pgfplots}
\usepackage{braket}
\usepackage{ragged2e}
\usepackage{appendix}
\numberwithin{equation}{section}
\usepackage{bbm}
\usepackage{xcolor}
\usepackage[export]{adjustbox}
\usepackage{siunitx,pslatex}
\usepackage{booktabs}
\usepackage{hyperref}
\usepackage{ulem}
\usepackage{caption}
\usetikzlibrary{decorations.pathmorphing, decorations.markings, arrows.meta, calc}
\usepgfplotslibrary{fillbetween}

\hypersetup{
    colorlinks,
    linkcolor={green!50!black},
    citecolor={magenta},
    urlcolor={blue!80!black}
}
\graphicspath{{Figures/}}

\begin{document}
	
	\title{Thermodynamic phase structure of planar black holes and solitons in Einstein-Maxwell-Scalar gravity}
 
	\author{\textbf{Som Abhisek Mohanty}\thanks{525ph1001@nitrkl.ac.in},
    ~\textbf{Sarbojoy Kanjilal}\thanks{425ph2026@nitrkl.ac.in},~\textbf{Subhash Mahapatra}\thanks{mahapatrasub@nitrkl.ac.in}
		\\\\\textit{{\small Department of Physics and Astronomy, National Institute of Technology Rourkela, Rourkela - 769008, India}}\\
	}
    \date{}
\maketitle

\begin{abstract}
We investigate the thermodynamic phase structure of planar charged hairy black holes and solitons in five-dimensional Einstein-Maxwell-Scalar gravity. We consider three gravitational models, namely, the one- and two-R-charge black hole (1RCBH and 2RCBH) models arising from consistent truncations of supergravity, and a bottom-up model. The corresponding soliton solutions are obtained through a double analytic continuation of the black hole geometries. By comparing the Gibbs free energies of the competing configurations, we construct the phase diagrams in the temperature, chemical potential, and magnetic flux parameter space. We find that the soliton phase is generally favored at lower temperatures, whereas the black hole phase dominates at higher temperatures. In the 1RCBH model, increasing the chemical potential suppresses the soliton-favored region, whereas increasing the magnetic flux enlarges it at fixed compactification length. The coexistence surfaces exhibit a nontrivial structure and terminate at a finite temperature. In contrast, in the 2RCBH model, both the chemical potential and magnetic flux lower the coexistence temperature, giving rise to ellipsoidal coexistence surfaces that terminate along circular boundaries at zero temperature. The bottom-up model exhibits a richer phase structure, with the coexistence temperature decreasing with increasing chemical potential and magnetic flux. We also find that the spatial compactification length influences the coexistence surfaces differently in the three models. These results reveal a strong model dependence of the interplay between temperature, chemical potential, magnetic flux, and spatial compactification in determining the black hole-soliton phase structure.
\end{abstract}

\section{Introduction}
The thermodynamic properties of asymptotically anti-de Sitter (AdS) spacetimes provide a valuable framework for exploring the connection between gravitational dynamics and strongly coupled quantum field theories through the gauge/gravity duality \cite{Maldacena:1997re, Gubser:1998bc, Witten:1998qj}. In particular, phase transitions involving AdS black holes have attracted considerable attention because they can encode important features of the phase structure of the dual field theories. A prominent example is the Hawking-Page transition \cite{Hawking:1982dh}, which, in the holographic context, is associated with the confinement-deconfinement transition of the boundary gauge theory \cite{Witten:1998zw}. The introduction of additional matter fields and conserved charges further enriches the thermodynamic behavior, offering opportunities to investigate a wider range of phenomena in strongly coupled systems. In particular, introducing a $U(1)$ gauge field can give rise to small/large black hole phase transitions that exhibit features analogous to the liquid-gas transition of Van der Waals fluids, including critical behavior and second-order phase transitions \cite{Chamblin:1999tk, Chamblin:1999hg, Cvetic:1999ne, Kubiznak:2012wp, Caldarelli:1999xj, Mahapatra:2016dae, Sahay:2010tx, Sahay:2010wi}. For reviews of these developments, see \cite{Kubiznak:2016qmn}.

The nature of the thermodynamic phase structure of AdS black holes is also closely related to the topology of their horizons. Unlike asymptotically flat spacetimes, AdS gravity admits black holes with spherical, planar, and hyperbolic horizon geometries, each of which can exhibit distinct thermodynamic behavior. In particular, for planar Schwarzschild-AdS black holes, the usual Hawking-Page transition between the black hole and thermal AdS does not occur. The planar black hole remains thermodynamically preferred over thermal AdS at any nonzero temperature. However, a different type of phase transition becomes possible when one of the planar horizon directions is compactified. In this setting, the black hole competes with an AdS soliton, a smooth horizonless geometry obtained through a double analytic continuation of the planar black hole solution \cite{Horowitz:1998ha}. The existence of this transition was first investigated in \cite{Surya:2001vj}, while the AdS soliton itself was introduced in the context of the AdS/CFT correspondence and a positive-energy conjecture in \cite{Horowitz:1998ha}. Subsequent investigations established further properties of this geometry, including its uniqueness and its role as the lowest-energy configuration for the relevant class of asymptotically AdS spacetimes \cite{Galloway:2001uv, Galloway:2002ai, Woolgar:2016axs}.

The thermodynamic competition between a planar AdS black hole and an AdS soliton is usually governed by the relative periodicities of the Euclidean time and compact spatial directions. More precisely, the transition is controlled by the ratio of the inverse temperature $\beta_b$ to the circumference $L_b$ of the compact spatial circle. The black hole phase is thermodynamically favored when the Euclidean time period is smaller than the spatial period, whereas the soliton dominates when the opposite condition holds. From the holographic perspective, these two geometries provide gravitational descriptions of the deconfined and confined phases, respectively \cite{Witten:1998zw}. This correspondence has motivated several applications of the AdS soliton in the study of strongly coupled gauge theories, including investigations of various features of holographic confinement, superconductor-insulator transitions, quantum chaos, complexity, etc., \cite{Anabalon:2021tua, Chatzis:2024kdu, Nishioka:2006gr, Nishioka:2009zj, Klebanov:2007ws, Jain:2020rbb, Shukla:2024wsu, Nongmaithem:2026rop}. As the planar black hole-soliton system offers a useful setting for investigating confinement-related phase transitions in theories defined on a compact spatial manifold, the work of \cite{Surya:2001vj}  triggered interest in many directions. These developments include the construction of supersymmetric soliton solutions \cite{Anabalon:2021tua} and the analysis of phase transitions in higher derivative theories \cite{Cai:2007wz, Sajadi:2026xpo}. More recently, the phase transition between neutral hairy planar black holes and solitons was explored in \cite{Anabalon:2019tcy, Anabalon:2016izw, Mohanty:2026hfg, Banerjee:2026dpt}.

A natural extension of this framework is to introduce gauge fields into the gravitational action. The presence of a $U(1)$ gauge field allows the black hole to carry electric charge, while the corresponding soliton can support a nontrivial magnetic flux associated with the compact spatial direction. The resulting competition between charged black holes and charged solitons is considerably richer than in the neutral case. In particular, the magnetic flux of the soliton provides an additional thermodynamic parameter, leading to an ensemble in which the phase structure can be studied by varying the flux while keeping the appropriate boundary data fixed. Early investigations of charged planar black holes and solitons revealed that the gauge field contribution can substantially modify the phase structure \cite{Banerjee:2007by}. In particular, charged soliton systems can exhibit phase transitions even at zero temperature, demonstrating that the competition between the two geometries need not be governed by thermal effects alone \cite{Anabalon:2022ksf}. More recent studies have also explored the possibility of richer phase structures, including the occurrence of multiple competing phases and triple points \cite{Quijada:2023fkc, Bravo-Gaete:2026hoe}. These developments indicate that the interplay between electric charge, magnetic flux, and spacetime geometry is an important ingredient in understanding the phase structure of holographic theories.

The inclusion of scalar fields provides another important direction for extending the black hole-soliton framework. Scalar fields appear naturally in a wide range of gravitational theories and play a particularly significant role in bottom-up holographic constructions. For instance, Einstein-Maxwell-Scalar (EMS) models have been extensively employed to investigate the thermodynamics and phase structure of strongly coupled gauge theories at finite temperature, chemical potential, and magnetic field \cite{Gubser:2008ny, DeWolfe:2010he, Bohra:2020qom, Jena:2022nzw, Dudal:2017max, Bohra:2019ebj}. In such models, the scalar field can encode the running of the effective coupling in the dual field theory, while its coupling to the gauge sector allows the influence of finite density and external fields to be incorporated. The scalar sector can also modify the thermodynamic properties of black holes and give rise to phase structures that are not present in the corresponding Einstein-Maxwell theories \cite{Astefanesei:2023sep, Guo:2021ere, Giribet:2014fla, Hennigar:2015wxa, Daripa:2024ksg, Priyadarshinee:2023cmi}. Given the importance of such models in holography, particularly in the context of holographic QCD, it is therefore worthwhile to investigate the thermodynamic competition between black holes and solitons when both gauge and scalar fields are present.

In the present work, we undertake a systematic investigation of the thermodynamic competition between charged black holes and solitons in several gravitational models, primarily within the framework of EMS theories with the following action
\begin{eqnarray}
S_{EMS}
= \frac{1}{16{\pi}{G_5}}\int \mathrm{d^5}x \ \sqrt{-g}  \left[
R
-\frac{f(\phi)}{4}\, F_{MN}F^{MN}
- \frac{1}{2}\, \partial_{M} \phi \partial^{M} \phi
- V(\phi)
\right],
\label{EMSAction}
\end{eqnarray}
where $R$ is the Ricci scalar associated with the five-dimensional bulk metric $g_{MN}$, $\mathcal{A}_M$ is the gauge field, $\phi$ is the scalar field with $V(\phi)$ being the potential of that scalar field, $F_{MN} = \partial_M \mathcal{A}_N - \partial_N \mathcal{A}_M$ is the Maxwell field strength, $f(\phi)$ is a gauge kinetic function that corresponds to the coupling between the Maxwell and scalar fields, and $G_5$ is the Newton's Gravitational constant in five dimensions. 

To make our analysis more comprehensive, we consider two complementary classes of EMS models, distinguished by different forms of the dilaton potential and gauge kinetic coupling function, each with its own advantages and limitations. The first consists of top-down constructions, namely, the one- and two-R-charge models, which arise from consistent truncations of higher-dimensional supergravity theories \cite{Behrndt:1998jd, Cvetic:1999ne}. The corresponding black hole solutions, commonly referred to as the 1RCBH and 2RCBH solutions \cite{DeWolfe:2011ts, DeWolfe:2012uv}, have been extensively used in holographic studies of QCD-like systems in the deconfined phase \cite{Lilani:2025wnd, Finazzo:2016psx, deOliveira:2024bgh, deOliveira:2025qwe, Karan:2023hfk, Ebrahim:2018uky}. Since these models originate from consistent truncations of supergravity theories, they have a well-defined higher-dimensional origin and are more firmly grounded in string theory. However, they do not necessarily capture all the characteristic features of QCD. The second class comprises bottom-up EMS models, which are generally constructed phenomenologically and have a less direct connection to string theory. Despite this limitation, they offer greater flexibility in incorporating QCD-inspired features and can reproduce several important properties of strongly coupled QCD matter \cite{Gubser:2008ny, DeWolfe:2010he, Gursoy:2010fj, Karch:2006pv, Gursoy:2007cb, Dudal:2018ztm, Mahapatra:2019uql, Herzog:2006ra, Knaute:2017opk, Critelli:2017oub, Rougemont:2017tlu}. For a more detailed discussion of bottom-up EMS models and their applications in holography, we refer the reader to the review \cite{Rougemont:2023gfz} and references therein. In the present work, we focus on a particular bottom-up EMS model \cite{Dudal:2017max, Bohra:2019ebj}, constructed using the potential reconstruction method \cite{Mahapatra:2018gig, He:2013qq, Arefeva:2018hyo, Arefeva:2018cli, Dudal:2021jav, Alanen:2009xs, Cai:2012xh, Toniato:2025gts}. This class of models has been extensively employed in holographic studies of strongly coupled QCD matter, particularly to investigate various aspects of the confined and deconfined phases.

These top-down and bottom-up models provide distinct settings in which to examine the effects of gauge and scalar fields on the black hole-soliton transition. In particular, we investigate the phase structure in a thermodynamic ensemble wherein both the chemical potential and the magnetic flux are held fixed. The resulting phase diagrams exhibit nontrivial features and demonstrate that the nature and location of the phase boundaries depend sensitively on the gravitational model and the thermodynamic parameters. By comparing the top-down and bottom-up constructions, we aim to identify common aspects as well as model-dependent effects associated with the introduction of the $U(1)$ charge. 

Indeed, our investigation reveals that the phase structure between planar black holes and solitons is nontrivially modified in the EMS gravity models considered here. The chemical potential, magnetic flux, and spatial compactification length not only alter the coexistence temperature but also significantly influence the shape, extent, and termination of the coexistence surfaces. While the 1RCBH model exhibits coexistence surfaces terminating at finite temperatures, the 2RCBH model admits ellipsoidal coexistence surfaces terminating in the zero-temperature limit. The bottom-up model displays a richer phase structure due to the existence of multiple black hole and soliton branches. These findings highlight the strong sensitivity of the black hole-soliton phase transition to the underlying EMS gravity model and its thermodynamic parameters.

The organization of the paper is as follows. In the next section, we present the 1R-charged black hole and soliton solutions in five dimensions and examine their thermodynamic properties and phase structure. In Section~\ref{2RCBH}, we extend the analysis to the 2R-charged black hole and soliton solutions and investigate their thermodynamics. Section~\ref{bottomupmodel} is devoted to the thermodynamic analysis of black hole and soliton solutions in the bottom-up holographic model. Finally, in Section~\ref{conclusion}, we summarize our results and discuss possible directions for future work.

\section{1R-charge solutions and their thermodynamics}
\label{1RCBH}
In this section, we study the EMS gravity-based 1R-charged hairy black hole and soliton solutions. These solutions constitute a special case of the more general top-down holographic STU model \cite{Cvetic:1999ne}. The STU model describes five-dimensional black brane solutions carrying three independent conserved Abelian R-charges. The 1R-charged sector is obtained by setting two of these three charges to zero. From the dual field-theory perspective, the resulting configurations can be interpreted as states of $\mathcal{N}=4$ super-Yang-Mills (SYM) theory at a finite chemical potential associated with a $U(1)$ subgroup of the $SO(6)$ R-symmetry. Essentially, the 1R-charge model is based on the following scalar potential and gauge kinetic functions:
\begin{eqnarray}
V(\phi) & = & - \frac{1}{\ell^2} \left( 8e^{\phi/\sqrt{6}} + 4e^{-\sqrt{2/3}\,\phi} \right), \nonumber \\
f(\phi) & = &  e^{-2\sqrt{2/3}\,\phi}\,,
\label{potential1RCBH}
\end{eqnarray}
where $\ell$ is the AdS length scale, which we will set to one from now on.

\subsection{1R-charged black hole solution and its thermodynamics}
Let us first discuss the black hole solution of the 1R-charge model. For this purpose, the following \textit{Ans\"atze} for the metric $g_{MN}$, gauge field $\mathcal{A}_M$, and scalar field $\phi$ is considered:
\begin{eqnarray}
& & ds_{b}^2 =e^{2A_b(r)}\left[-h_b(r)\,dt_{b}^2+dx_b^2+\sum_{i=2}^{3} dx_i^2\right]+\frac{e^{2B_b(r)}}{h_b(r)}\,dr^2, \nonumber \\
& & \mathcal {A}_M= \mathcal{A}_t(r) dt_b + \mathcal{A}_{x_b} dx_b ,~~~~~~~\phi=\phi(r)\,,
\label{ansartz1RCBH}
\end{eqnarray}
where $r$ is the usual holographic radial coordinate, which ranges from $r = r_h$ (horizon radius) to  $r = \infty$ (asymptotic boundary), $A_b(r)$ and $B_b(r)$ are the warp factors, and $h_b(r)$ is the blackening function. We take the spatial coordinate $x_b$ to be compact, i.e., $0 \leq x_b \leq L_b$, while the remaining spatial coordinates $x_i$ are taken to be noncompact (extended). The temporal component of the gauge field $\mathcal{A}_t$ only has radial dependence, whereas $\mathcal{A}_{x_b}$ is constant.

The 1R-charge black hole (1RCBH) solution is given by \cite{DeWolfe:2010he}
\begin{eqnarray}
& & A_b(r) = \ln(r)+\frac{1}{6}\ln\!\left(1+\frac{q_b^2}{r^2}\right),
\qquad B_b(r) = -\ln(r)-\frac{1}{3}\ln\!\left(1+\frac{q_b^2}{r^2}\right),\nonumber \\
& & h_b(r) = 1-\frac{r_h^2(r_h^2+q_b^2)}{r^2(r^2+q_b^2)}, \qquad
\mathcal{A}_t(r)=\frac{r_h q_b}{\sqrt{r_h^2+q_b^2}}
\left(1-\frac{r_h^2+q_b^2}{r^2+q_b^2}\right),\nonumber \\
& & \phi_b(r) = -\sqrt{\frac{2}{3}}\,
\ln\!\left(1+\frac{q_b^2}{r^2}\right), \qquad
V_b(r)= -\frac{4 \left(q_b^2 + 3 r^2\right)}{\left(r^4 \left(q_b^2 + r^2\right)\right)^{1/3}},\nonumber \\
& & f_b(r) = \left(1 + \frac{q_b^2}{r^2}\right)^{4/3}.
\label{1RCBHeq}    
\end{eqnarray}
where $q_b$ is related to the total charge of the black hole and $r_h$ is the radius of the event horizon.  

Using the boundary expansion of the gauge field $\mathcal{A}_t$, we can obtain the $U(1)$ R-charge chemical potential $\mu$ and total charge of the black hole $Q$ as
\begin{eqnarray}
   & &  \mu = \frac{r_h q_b}{ \sqrt{q_b^2 + r_h^2}}\,, \quad
   Q = \frac{L_b V_2}{8 \pi G_5} \left(q_b r_h \sqrt{q_b^2+r_h^2}\right)\,.
   \label{chargedensity1RCBH}
\end{eqnarray}
It would also be useful to note the relation between the parameters $Q$ and $\mu$. This is given by
\begin{eqnarray}
& &  Q = \frac{L_b V_2}{8 \pi  G_5}\left(q_b^2 + r_h^2 \right)\mu\,.
    \label{charge1R} 
\end{eqnarray}
To study the thermodynamics of the black hole, we also need the temperature and entropy of the black hole. These are given by
\begin{eqnarray}
& &  T  = \frac{2 r_h^2 - \mu^2}{2 \pi \sqrt{r_h^2-\mu^2}}\,, \nonumber \\
& & S = \frac{A_H}{4 G_5}=\frac{r_h^4 L_b V_2}{4 G_5 \sqrt{r_h^2 - \mu^2}}\,,
\label{temperatureentropy1rCbH} 
\end{eqnarray}
where $A_H$ is the area of the black hole horizon and $V_2$ is the unit volume of the two-dimensional boundary space. The positivity of the temperature requires that $r_h\geq \mu$. This condition also ensures that the black hole can not become extremal for any $\mu$ and $r_h$ values, which in turn suggests that the black hole solution will exist only above a minimum temperature (see below for more details). 

To analyze the thermodynamic stability of the 1RCBH solution, we also need to determine its mass and free energy. These quantities can be computed using the holographic renormalization procedure \cite{Balasubramanian:1999re,Kim:2016dik}, which provides a systematic framework for extracting the thermodynamic properties of asymptotically AdS spacetimes. In this approach, the thermodynamic quantities are obtained from the regularized on-shell action by supplementing the bulk action with the appropriate scalar and boundary counterterms. For the EMS theory described by Eq.~(\ref{EMSAction}), the renormalized action is constructed by removing the divergent contributions arising at the asymptotic boundary. Explicitly, we have
\begin{eqnarray}
  & &   S^{b}_{ren} = S_{EMS}^{b} + S_{GH}^{b} + S_{BK}^{b} +S_{SCT}^{b} \,,
    \label{actionregGibbs}
\end{eqnarray}
where
\begin{eqnarray}
 & & S_{EMS}^{b} = \frac{1}{16 \pi G_5} \int_{\mathcal{M}} \mathrm{d^5}x \sqrt{-g}\left[ -\frac{1}{6} f(\phi) F^2 +\frac{2 V(r)}{3} \right]\,, \quad
    S_{GH}^{b} = \frac{1}{8 \pi G_5} \int_{\partial \mathcal{M}} \mathrm{d^4}x \ \sqrt{-\gamma} \ \Theta\,, \nonumber \\
& & S_{BK}^{b} = -\frac{1}{16 \pi G_5} \int_{\partial \mathcal{M}} \mathrm{d^4}x \ \sqrt{-\gamma} \left[6 - R^{(4)}\right]\,, \quad
      S_{SCT}^{b} = \frac{1}{8 \pi G_5} \int_{\partial M} \mathrm{d^4}x \sqrt{-\gamma} \left(c_1 \phi^2 \right). \nonumber \\
\label{countertermn1D51RCBH}  
\end{eqnarray}
Here the first term ($S_{EMS}^{b}$) represents on-shell bulk action for the EMS theory, the second term ($S_{GH}^{b}$) is the standard Gibbons-Hawking (GH) surface term \cite{PhysRevD.15.2752}, the third term ($S_{BK}^{b}$) corresponds to the Balasubramanian-Kraus (BK) counterterms\cite{Balasubramanian:1999re, Kraus:1999di}, the last term ($S_{SCT}^{b}$) stands for the scalar field counterterms and is required to cancel the divergences coming from the scalar field~\cite{Kim:2016dik}. The quantity $\gamma$ represents the induced metric on the boundary $\partial \mathcal{M}$, whereas $R^{(4)}$ is the Ricci scalar constructed from the induced metric $\gamma$. $R^{(4)}$ vanishes for the planar geometries under consideration. $\Theta_{\mu\nu}$ represents the extrinsic curvature having trace $\Theta$. Note that the scalar field does not introduce any additional divergences in the on-shell action. The scalar counterterm $S_{SCT}^{b}$, with $c_1=-1/2$, is added to ensure that the differential first law of thermodynamics is satisfied. Similarly, no new counterterm is needed for the gauge field, as it falls off sufficiently fast near the boundary. Substituting the solution (\ref{1RCBHeq}) into (\ref{countertermn1D51RCBH}), the various terms of the regularized action reduce to
\begin{eqnarray}
    & &  S_{EMS}^{b} = \left. \frac{\beta_b L_b V_2}{16 \pi G_5}\left[-\frac{2 \left( r_h^8 \mu^2 + 2 r^2 r_h^4 \mu^4 + 5 r^4 r_h^2 (r_h^2 - \mu^2) \mu^2 + 3 r^6 (r_h^2 - \mu^2)^2 \right)}{3 (r_h^2 - \mu^2) \left( r_h^2 \mu^2 + r^2 (r_h^2 - \mu^2) \right)}\right] \right|_{r = r_h}^{r = \xi}, \nonumber \\
  & &    S_{GH}^{b} = \frac{\beta_b L_b V_2}{16 \pi G_5}\left[-\frac{4 r_h^6}{r_h^2 - \mu^2} + \frac{16 r_h^2 \mu^2}{3(r_h^2 - \mu^2)} \xi^2 + 8 \xi^4\right], \nonumber \\
  & &    S_{BK}^{b} = \frac{\beta_b L_b V_2}{16 \pi G_5}\left[\frac{9 r_h^8 - 9 r_h^6 \mu^2 + 2 r_h^4 \mu^4}{3 (r_h^2 - \mu^2)^2} - \frac{4 r_h^2 \mu^2}{(r_h^2 - \mu^2)}\xi^2 - 6 \xi^4\right], \nonumber \\
 & &    S_{SCT}^{b} = \frac{\beta_b L_b V_2}{16 \pi G_5}\left[-\frac{2 r_h^4 \mu^4}{3 (r_h^2 - \mu^2)^2}\right].
\end{eqnarray}
where $\xi$ is the UV cutoff. This leads to
\begin{equation}
    S_{ren}^b = \frac{\beta_b L_b V_2}{16 \pi G_5}\left(\frac{r_h^6}{r_h^2 - \mu^2}\right).
\end{equation}
From the above expression, we get the renormalized Gibbs free energy for the 1R-charged black hole as
\begin{equation}
    \mathcal{G}_b = - \frac{S_{ren}^b}{\beta_b} = -\frac{L_b V_2}{16 \pi G_5}\left(\frac{r_h^6}{r_h^2 - \mu^2}\right).
    \label{1RCBHfreeenergy}
\end{equation}
It would be convenient to express the Gibbs free energy $\mathcal{G}_b$ in terms of $\mu$ and $T$. This can be done by first solving for $Q$ in terms of $T$ and $r_h$ from (\ref{temperatureentropy1rCbH}) and substituting it into (\ref{charge1R}), and finally solving for $r_h$ in terms of $\mu$ and $T$. Essentially, we have
\begin{equation}
    r_h(\mu, T) = \frac{\sqrt{\pi^2 T^2 + \mu^2 + \pi T \sqrt{\pi^2 T^2 - 2\mu^2}}}{\sqrt{2}}.
    \label{zhintermsofTmu}
\end{equation}
Now substituting (\ref{zhintermsofTmu}) into (\ref{1RCBHfreeenergy}), we get 
\begin{equation}
    \mathcal{G}_b(\mu,T) =-\frac{L_b V_2}{64 \pi G_5}\frac{\left(\pi^2 T^2 + \mu^2 + \pi T\sqrt{\pi^2 T^2 - 2 \mu^2}\right)^3}{\left(\pi^2 T^2 - \mu^2 + \pi T\sqrt{\pi^2 T^2 - 2 \mu^2}\right)}.
\end{equation}
It can be straightforwardly seen that the Gibbs free energy satisfies the differential form of the first law
\begin{eqnarray}
& & d\mathcal{G} = -S dT - Q d\mu\,, 
\end{eqnarray}
with entropy and charge density given by
\begin{eqnarray}
& & S = -\left. \frac{\partial \mathcal{G}}{\partial T} \right|_{\mu}, \quad
Q = -\left. \frac{\partial \mathcal{G}}{\partial \mu} \right|_T\,.    
\end{eqnarray}
This, as expected, matches that of our earlier equations (\ref{temperatureentropy1rCbH}) and (\ref{chargedensity1RCBH}). 

From the renormalized action, and using the Arnowitt-Deser-Misner (ADM) decomposition, we can further compute the corresponding stress-energy tensor
\begin{equation}
     T^{\mu\nu} =\frac{1}{8 \pi G_5} \left[ \Theta \gamma^{\mu\nu} - \Theta^{\mu\nu} + \frac{2}{\sqrt{-\gamma}}\frac{\delta\mathcal{L}_{ct}}{\delta \gamma_{\mu\nu}} \right] \,,
\label{stresstensor}
\end{equation}
where $\mathcal{L}_{ct}$ is the Lagrangian of the counterterms only. Explicitly, we have 
\begin{eqnarray}
& & T_{\mu\nu} =\frac{1}{8 \pi G_5} \left[ \Theta \gamma_{\mu\nu} - \Theta_{\mu\nu}- 3 \gamma_{\mu\nu} + \gamma_{\mu\nu}\left(c_1\phi^2\right) \right]  \,.   
\end{eqnarray}
The mass of the black hole is calculated from the $tt$ component of the stress-energy tensor $T_{\mu\nu}$ as in \cite{Brown:1992br}
\begin{eqnarray}
& &    M_b = \int_\Sigma \ d^3 x \sqrt{\sigma} u^{\mu} T_{\mu\nu} K^{\nu}  \,,    
\end{eqnarray}
where $K^{\nu}$ denotes a Killing vector generating an isometry of the boundary spacetime, $\Sigma$ represents a spacelike surface in $\partial\mathcal{M}$, $\sigma$ denotes the three-dimensional spatial metric, and $u^\mu$ is the timelike unit normal to the spacelike surface $\Sigma$. Explicitly, the mass of the 1R-charged black hole is
\begin{equation}
    M_b = \frac{L_b V_2}{16  \pi G_5}\left(\frac{3 r_h^6}{r_h^2 - \mu^2}\right)\,.
\end{equation}
This expression satisfies the expected thermodynamic relation $\mathcal{G}_b = M_b - T S - \mu\, Q$. This mass expression also matches with the coefficient of the $r^{-4}$ term in the near-boundary expansion of the blackening function $h_b(r)$, which is consistent with \cite{Anabalon:2014fla}, where the authors proposed that the coefficient of the first subleading term of the blackening function should be identified with the mass of the spacetime that asymptotically approaches AdS spacetime. Moreover, the pressure, extracted from the spatial components of the stress-energy tensor $T_{\mu\nu}$, also satisfies the thermodynamic relation $\mathcal{G}_b= - P_b$. This provides a nontrivial consistency check of thermodynamic expressions of the 1RCBH solutions.
\begin{figure}[htbp]
\centering
\begin{minipage}[t]{0.48\linewidth}
\centering
\includegraphics[width=\linewidth]{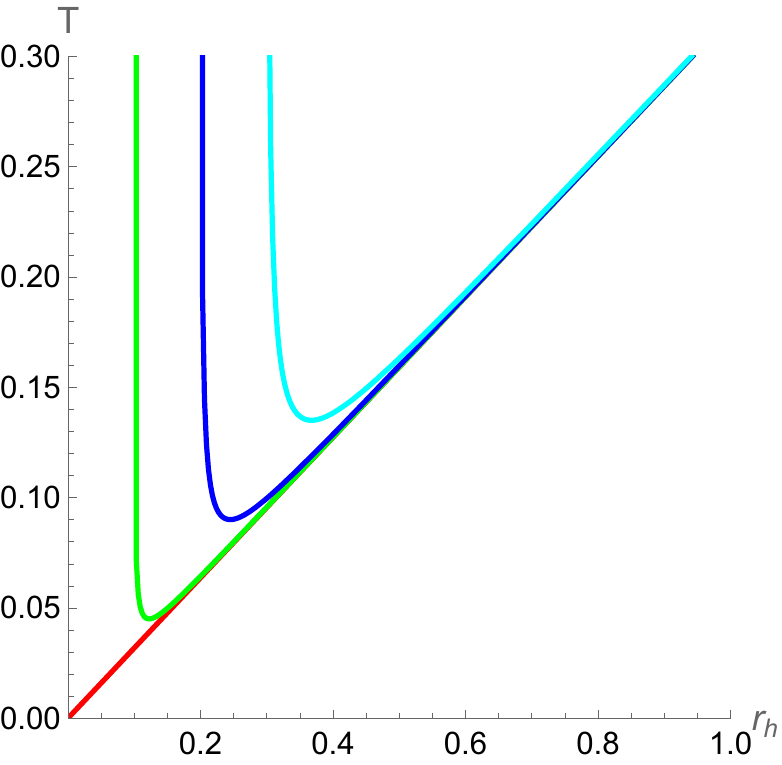}
\caption{\small Hawking temperature $T$ as a function of horizon radius $r_h$ at various values of the chemical potential for the 1R-charged black hole. Here $G_5 = 1$ is used. Red, green, blue and cyan curves correspond to $\mu = 0$, $0.1$, $0.2$, and $0.3$, respectively.  }
\label{rhvsTemp1RBH}
\end{minipage}
\hfill
\begin{minipage}[t]{0.48\linewidth}
\centering
\includegraphics[width=\linewidth]{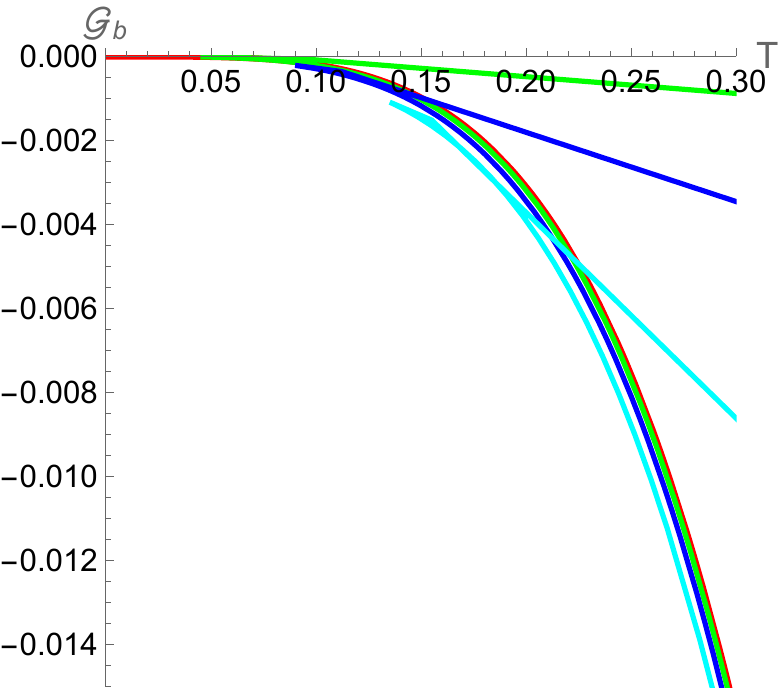}
\caption{\small Gibbs free energy $\mathcal{G}_b$ of the 1R-charged black hole as a function of temperature $T$ at various values of chemical potential. Here $G_5=1$ and $V_2=1$ are used. Red, green, blue and cyan curves correspond to $\mu = 0$, $0.1$, $0.2$, and $0.3$, respectively. }
\label{Tempvsfreeenergy1RBH}
\end{minipage}
\end{figure}

The thermodynamic phase structure of 1R-charged black hole is shown in Figs.~\ref{rhvsTemp1RBH} and \ref{Tempvsfreeenergy1RBH}. For any fixed finite  chemical potential, there are two branches of black holes - one large and one small - in the 1RCBH solution. The large black hole branch (large $r_h$ solution) is thermodynamically stable and exhibits a positive specific heat. On the other hand, the small black hole branch (small $r_h$) solution is thermodynamically unstable and exhibits negative specific heat. Both branches exist only above a certain minimum temperature $T_{min}$, below which they cease to exist. The minimum temperature and corresponding horizon radii can be computed from Eq.~(\ref{temperatureentropy1rCbH}), and are given by
\begin{eqnarray}
 T_{min} = \frac{\sqrt{2}\mu}{\pi}\,, \quad r_h^{min} = \sqrt{\frac{3}{2}}\mu\,.   
\end{eqnarray}
The minimum temperature therefore exists only for finite $\mu$, whereas for $\mu=0$ it vanishes. Accordingly, there exists one black hole branch for $\mu=0$, which remains stable for all temperature. This is expected considering that for $\mu=0$ the 1RCBH geometry reduces to the standard planar Schwarzschild black hole. 

The Gibbs free energy at fixed chemical potential is shown in Fig.~\ref{Tempvsfreeenergy1RBH}. The figure shows that the large black hole branch has a lower Gibbs free energy than the small black hole branch throughout the temperature range considered. Thus, the large black hole branch is not only thermodynamically stable but also globally preferred over the small black hole branch at all temperatures. Accordingly, in our subsequent analysis of the phase transition between the black hole and soliton phases, we will consider only the thermodynamically favored large black hole branch.

\subsection{1R-charged soliton solution and its thermodynamics}
The AdS soliton geometry can be obtained from the planar black hole metric (\ref{ansartz1RCBH}) through a double Wick rotation,
$(t_b \to i x_s,~x_b \to i t_s )$,
together with the analytic continuation of the black hole charge,
$(q_b \to -i q_s)$ \cite{Anabalon:2021tua}. These transformations yield the following line element for the AdS soliton solution:
\begin{eqnarray}
    & & ds_s^2 =\Big[-e^{2 A_s(r)}dt_s^2 + \frac{e^{2 B_s(r)}}{h_s(r)}dr^2 + e^{2 A_s(r)}h_s(r) dx_s^2 +\sum_{i=2}^{3} dx_i^2\Big]\,,\nonumber\\
& & \mathcal A_M = \mathcal{A}_t dt_s + \mathcal{A}_s(r) dx_s\,,
\quad \phi=\phi(r).
    \label{solitonmet1R}
\end{eqnarray}
Explicitly, the soliton solution takes the form
\begin{eqnarray}
& & A_s(r) = \ln(r)+\frac{1}{6}\ln\!\left(1-\frac{q_s^2}{r^2}\right),
\qquad
B_s(r) = -\ln(r)-\frac{1}{3}\ln\!\left(1-\frac{q_s^2}{r^2}\right),\nonumber \\
& & h_s(r) = 1-\frac{r_0^2(r_0^2-q_s^2)}
{r^2(r^2-q_s^2)},
\qquad
\mathcal{A}_s(r) =  -\frac{q_s r_0 \sqrt{r_0^2 - q_s^2}}{r^2-q_s^2} + \frac{q_s r_0}{\sqrt{r_0^2 - q_s^2}},\nonumber \\
& & \phi_s(r) = -\sqrt{\frac{2}{3}}\,
\ln\!\left(1-\frac{q_s^2}{r^2}\right), \qquad
V_s(r)=\frac{4 \left(q_s^2 - 3 r^2\right)}{r^{4/3} \left(-q_s^2 + r^2\right)^{1/3}},\nonumber\\
& & f_s(r) = \left(1 - \frac{q_s^2}{r^2}\right)^{4/3}.  
\label{1RCBHeqsoliton}
\end{eqnarray}
One can verify explicitly that the above soliton configuration satisfies the Einstein-Maxwell-Scalar equations of motion for the potential and gauge kinetic functions given in Eq.~(\ref{potential1RCBH}). Note that here only the spatial component $\mathcal{A}_s$ of the gauge field has the radial dependence, whereas the temporal component $\mathcal{A}_t$ is a constant. In this solution, the radial interval is finite, and spacetime is smoothly capped off at $r = r_0$, with the function $h_s(r)$ vanishing at $r_0$, i.e., $h_s(r_0) = 0$. 
Here, the spatial coordinate $x_s$ is compact, with periodicity $L_s$, such that $0\leq x_s \leq L_s$. Requiring regularity at the soliton tip fixes the periodicity of $x_s$ to be
\begin{eqnarray}
& & L_s = \frac{4 \pi e^{B_s(r_0)}}{e^{A_s(r_0)} h_s'(r_0)}  =  \frac{2\pi \sqrt{r_0^2-q_s^2}}
{2r_0^2-q_s^2}\,.    
\end{eqnarray}
Therefore, the regularity of the solution forces $r_0>q_s$. We can moreover find the net magnetic flux $\mathcal{B}$ of the soliton as
\begin{eqnarray}
& & \mathcal{B} = \int \mathcal{A}_s (r = \infty) dx_s = \frac{q_s r_0}{\sqrt{r_0^2-q_s^2}} L_s. 
\end{eqnarray}

Similarly to the black hole case, the regularized action and the thermodynamic quantities of the soliton can be obtained via the holographic renormalization method. Note that, since the asymptotic structures of the 1R-charged soliton and the black hole are similar, the corresponding boundary counterterms take the same form. Therefore, expressions of various terms in the regularized action are given by
\begin{eqnarray}
& & S_{EMS}^{s} = \frac{\beta_s L_s V_2}{16 \pi G_5}\left.\left[-2 r^4 - \frac{2 r_0^2 \mathcal{B}^2 \left(r_0^6 - 2 r^2 r_0^2 \mathcal{B}^2 + 2 r^4 \left(r_0^2 + \mathcal{B}^2\right)\right)}{3 \left(r_0^2 + \mathcal{B}^2\right) \left(r_0^2 \mathcal{B}^2 - r^2 \left(r_0^2 + \mathcal{B}^2\right)\right)}\right]\right|_{r = r_0}^{r = \xi},\nonumber \\
& & S_{GH}^{s} = \frac{\beta_s L_s V_2}{16 \pi G_5}\left[-\frac{4 r_0^6}{r_0^2 + \mathcal{B}^2} - \frac{16 r_0^2  \mathcal{B}^2}{3 \left(r_0^2 + \mathcal{B}^2\right)}\xi^2 + 8 \xi^4\right], \nonumber \\
& & S_{BK}^{s} = \frac{\beta_s L_s V_2}{16 \pi G_5}\left[\frac{9 r_0^8 + 9 r_0^6 \mathcal{B}^2 + 2 r_0^4 \mathcal{B}^4}{3 \left(r_0^2 + \mathcal{B}^2\right)^2} + \frac{4 r_0^2  \mathcal{B}^2}{r_0^2 + \mathcal{B}^2}\xi^2 -6 \xi^4\right],\nonumber \\
& & S_{SCT}^{s} = \frac{\beta_s L_s V_2}{16 \pi G_5}\left[\frac{-2 r_0^4 \mathcal{B}^4}{3 (r_0^2 + \mathcal{B}^2)^2}\right].
\label{solitonaction}
\end{eqnarray}
The renormalized action for the soliton is obtained by combining the above contributions. As expected, all divergences cancel out, yielding
\begin{eqnarray}
& & S_{ren}^s = \frac{\beta_s L_s V_2}{16 \pi G_5} \left(\frac{ r_0^6}{ r_0^2 + \mathcal{B}^2}\right)\,.    
\end{eqnarray}
The renormalized Gibbs free energy of the soliton phase is then given by
\begin{eqnarray}
& & \mathcal{G}_s = -\frac{ S_{ren}^s}{\beta_s}
    = - \frac{ L_s V_2}{16 \pi G_5} \left(\frac{r_0^6}{ r_0^2 + \mathcal{B}^2}\right).
    \label{Gibbsenergy1Rsoliton}
\end{eqnarray}
As in the 1R-charged black hole case, one can obtain the stress-energy tensor for the soliton phase analogously. The energy of the 1R-charged AdS soliton is then determined from the $tt$ component of the stress-energy tensor. Explicitly, this is computed as
\begin{eqnarray}
& & M_s = -\frac{L_s V_2}{16 \pi G_5}\left(\frac{r_0^6}{ r_0^2 + \mathcal{B}^2}\right). 
\end{eqnarray}
We see that the energy of the 1R-charged soliton is negative. Also, this expression is in agreement with Eq.~(\ref{Gibbsenergy1Rsoliton}), i.e., $\mathcal{G}_s = M_s$, providing a further consistency check of the analysis.

One can compare the energy of the 1R-charged black hole with that of the corresponding soliton. The energy difference is given by
\begin{eqnarray}
& & \Delta M = M_b - M_s = \frac{L_b V_2}{16 \pi G_5}\left(\frac{3 r_h^6}{r_h^2-\mu^2}+ \frac{r_0^6}{r_0^2+\mathcal{B}^2}\right).
\label{energydifference1R}
\end{eqnarray}
Since both terms in the above expression are positive (as $r_h\geq \mu$), the energy of the 1R-charged soliton is always lower than that of the corresponding black hole, thereby satisfying the Horowitz-Myers conjecture \cite{Horowitz:1998ha}.

\subsection{Phase transition between 1R-charged black hole and soliton}
Now we discuss the thermodynamic phase structure of the 1R-charged black hole and soliton solutions. Before calculating their free energy difference, we first need to match their asymptotic boundary geometries \cite{Surya:2001vj,Dutta:2006vs,Banerjee:2007by}, i.e.,
\begin{eqnarray}
& & \left. \sqrt{g_{\tau_b \tau_b}} \beta_b \right|_{r \to \infty} = \left. \sqrt{g_{\tau_s \tau_s}} \beta_s \right|_{r \to \infty} , \nonumber\\
& & \left. \sqrt{g_{x_b x_b}} L_b \right|_{r \to \infty} = \left. \sqrt{g_{x_s x_s}} L_s \right|_{r \to \infty} .
\end{eqnarray}
This matching requires the temporal and spatial periodicities to be equal, i.e., $\beta_b = \beta_s$, and $L_b = L_s$. Using these relations, the Gibbs free energy difference between the 1R-charged black hole and soliton solutions is given by
\begin{eqnarray}
& & \Delta \mathcal{G} = \frac{ L_b V_2}{16 \pi G_5} \left(\frac{r_0^6}{ r_0^2 + \mathcal{B}^2} -\frac{r_h^6}{r_h^2 - \mu^2}\right).
\end{eqnarray}
From the above expression, one can infer that depending on the parameters that characterize the 1R-charge black hole and soliton solutions, the Gibbs free energy difference $\Delta \mathcal{G}$ can  change its sign, signaling a transition between these two solutions. In particular, when $\Delta\mathcal{G} > 0$, the soliton phase has a lower free energy and therefore dominates the phase space, while for $\Delta\mathcal{G} < 0$, the black hole phase dominates. The condition $\Delta \mathcal{G} =0$ corresponds to the phase coexistence surface.

To investigate the thermodynamic competition between the soliton and black hole phases over the full parameter space, it is convenient to introduce the dimensionless variables
\begin{equation}
u=\frac{\mu}{r_0},\qquad b=\frac{\mathcal{B}}{r_0},\qquad
y=\frac{r_h^2}{r_0^2}\,.
\label{eq:dimensionlessvariables1RCBH}
\end{equation}
In terms of these variables, the free energy difference becomes
\begin{equation}
\Delta\mathcal{\Tilde{G}}=\frac{16\pi G_5}{L_bV_2r_0^4}\Delta\mathcal{G}
=\frac{1}{1+b^2}-\frac{y^3}{y-u^2}\,,
\label{eq:dimensionlessdeltaG1RCBH}
\end{equation}
with $y>u^2$. Accordingly, the phase structure can be characterized by the dimensionless function
\begin{equation}
F(y)=(1+b^2)y^3-y+u^2\,,
\label{eq:phasepolynomial1RCBH}
\end{equation}
Note that the sign of the free energy difference is determined entirely by the sign of $F(y)$. In particular, $F(y)<0$ corresponds to the soliton phase, while $F(y)>0$ corresponds to the black hole phase. The coexistence condition is therefore equivalent to the cubic equation $F(y)=0$. The structure of the phase boundary can be understood by examining the extrema of $F(y)$. Specifically, $F(y)$ has a minima at
\begin{equation}
y_{\min}=\frac{1}{\sqrt{3(1+b^2)}}\,,
\label{eq:ymin1RCBH}
\end{equation}
with the corresponding minimum value
\begin{equation}
F(y_{\min})=u^2-\frac{2}{3\sqrt{3(1+b^2)}}\,.
\label{eq:Fmin1rcbH}
\end{equation}
Consequently, for nonzero $u$, two distinct positive roots of $F(y)=0$ exist when
\begin{equation}
u^2<\frac{2}{3\sqrt{3(1+b^2)}}\,.
\label{eq:tworootscondition1RCBH}
\end{equation}
Denoting these roots by $y_-$ and $y_+$, with $y_-<y_+$, the free energy difference is positive in the interval $y_-<y<y_+$ and negative outside it.

However, it is important to distinguish between the two black hole branches when interpreting these roots. As discussed earlier, for a given chemical potential, the thermodynamically favored large black hole branch is characterized by $r_h^2>3\mu^2/2$, which translates into the restriction $y>3u^2/2$. Evaluating $F(y)$ at the limiting value of the horizon radius, we obtain
\begin{equation}
F\left(\frac{3u^2}{2}\right)
=\frac{u^2}{8}\left[27(1+b^2)u^4-4\right]\,.
\end{equation}
Therefore, whenever the inequality in Eq.~\eqref{eq:tworootscondition1RCBH} is satisfied, the two positive roots obey
\begin{equation}
u^2<y_-<\frac{3u^2}{2}<y_+\,.
\end{equation}
The smaller root $y_-$ thus belongs to the thermodynamically unstable small black hole branch, whereas the larger root $y_+$ belongs to the thermodynamically favored large black hole branch. Consequently, only the larger root is relevant to the thermodynamic competition between the favored black hole and soliton configurations. Within the domain of the large black hole branch, the soliton phase is favored for $3u^2/2<y<y_+$, whereas the black hole phase is favored for $y>y_+$.

At equality in Eq.~\eqref{eq:tworootscondition1RCBH}, the two positive roots merge into a double root. The corresponding degeneracy condition is
\begin{equation}
27(1+b^2)u^4=4\,.
\label{eq:criticalcondition}
\end{equation}
Interestingly, under this condition, the double root coincides precisely with the limiting value of the horizon radius separating the large and small black hole branches, i.e.,
\begin{equation}
y_-=y_+=y_{\min}=\frac{3u^2}{2}\,.
\end{equation}
For parameters satisfying $27(1+b^2)u^4>4$, the cubic has no positive roots, and the black hole phase is thermodynamically favored throughout its existence domain. Equation~\eqref{eq:criticalcondition} therefore determines the termination boundary of the coexistence surface.

\begin{figure}[htbp]
\centering
\includegraphics[width=0.5\linewidth]{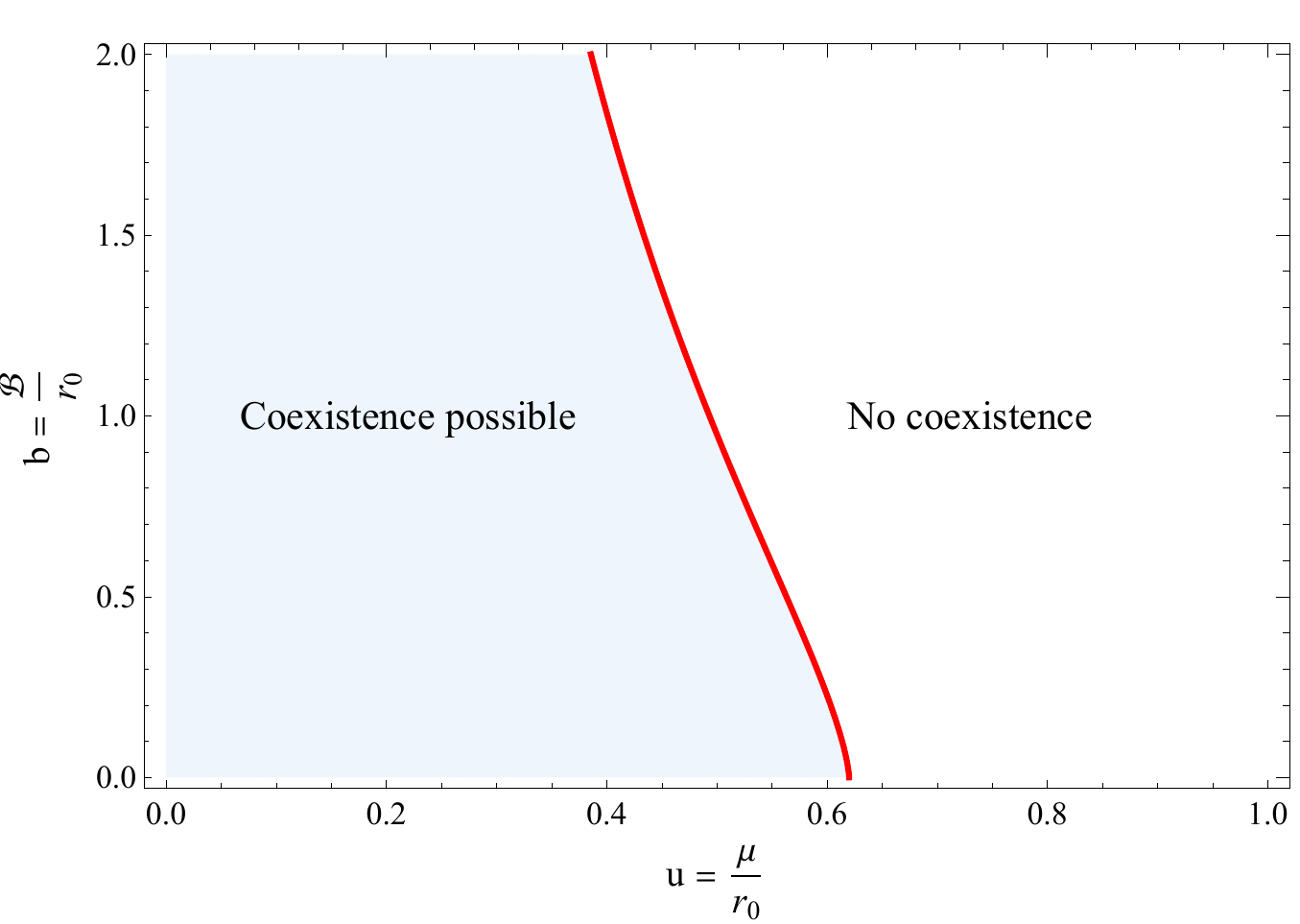}
\caption{ \small The termination boundary of the coexistence surface in the $(u,b)$ plane. }
\label{phasetranslineIRCBH}
\end{figure}

This classification can equivalently be expressed in terms of the reduced discriminant of the cubic polynomial,
\begin{equation}
\mathcal{D}=4-27(1+b^2)u^4\,.
\label{eq:cubicdiscriminant1RCBH}
\end{equation}
For nonzero $u$, the condition $\mathcal{D}>0$ corresponds to two distinct positive roots, only one of which represents a coexistence point on the thermodynamically favored black hole branch. The condition $\mathcal{D}=0$ describes their merger, whereas for $\mathcal{D}<0$, the cubic has only one real root, which is negative, leaving no coexistence point in the physical domain. The boundary separating these regimes is given by
\begin{equation}
b_c(u)=\sqrt{\frac{4}{27u^4}-1}\,,
\label{eq:criticalcurve1RCBH}
\end{equation}
where the right-hand side is real and nonnegative. This relation provides a compact representation of the region in the $(u,b)$ plane in which thermodynamic coexistence is possible. In particular, at fixed $u$, increasing the dimensionless magnetic flux beyond the boundary eliminates the soliton-favored interval on the large black hole branch. Similarly, at fixed $b$, increasing the dimensionless chemical potential can eliminate this interval. This structure is more clearly illustrated in Fig.~\ref{phasetranslineIRCBH}, where the red curve separates the region of parameter space in which thermodynamic coexistence is possible from the region in which it is absent. In the shaded region, a phase transition between the soliton and large black hole configurations can occur upon varying $y$, whereas in the unshaded region, the black hole phase remains thermodynamically favored wherever it exists. 

\begin{figure}[htbp]
\centering
\begin{minipage}[t]{0.48\linewidth}
\centering
\includegraphics[width=\linewidth]{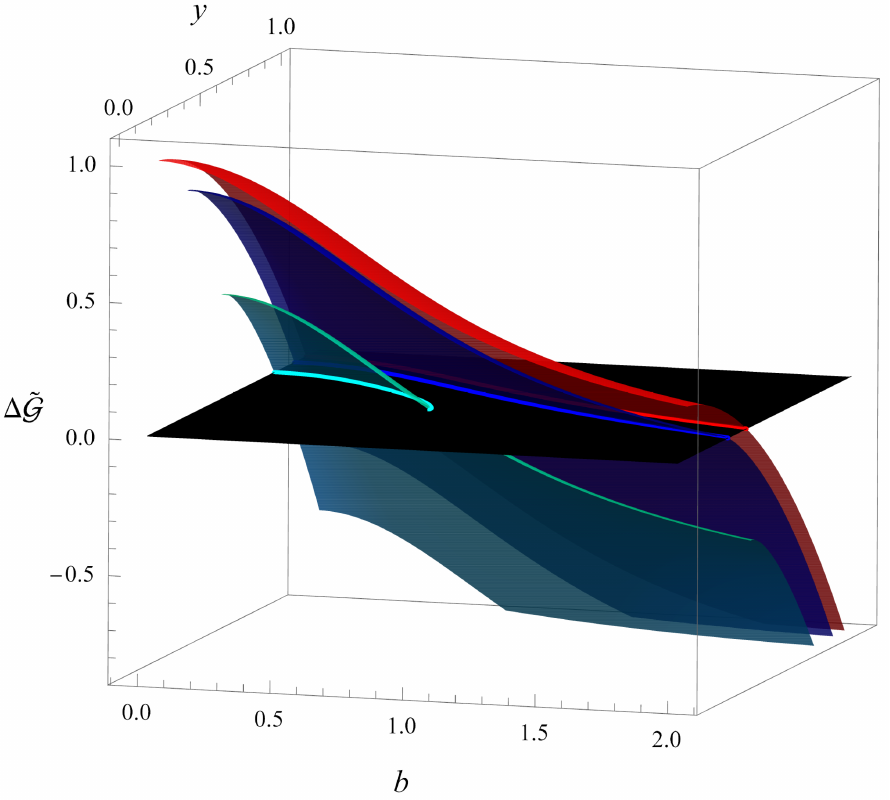}
\caption{ \small Rescaled Gibbs free energy difference $\Delta\mathcal{\Tilde{G}}$ as a function of $y$ and $b$ for $u =0.2$ (red surface), $u=0.4$ (blue surface) and $u = 0.55$ (cyan surface). The black plane indicates $\Delta\mathcal{\Tilde{G}}=0$ surface.}
\label{phasetransition1RCBH3Dplotvaryingmu}
\end{minipage}
\hfill
\begin{minipage}[t]{0.48\linewidth}
\centering
\includegraphics[width=\linewidth]{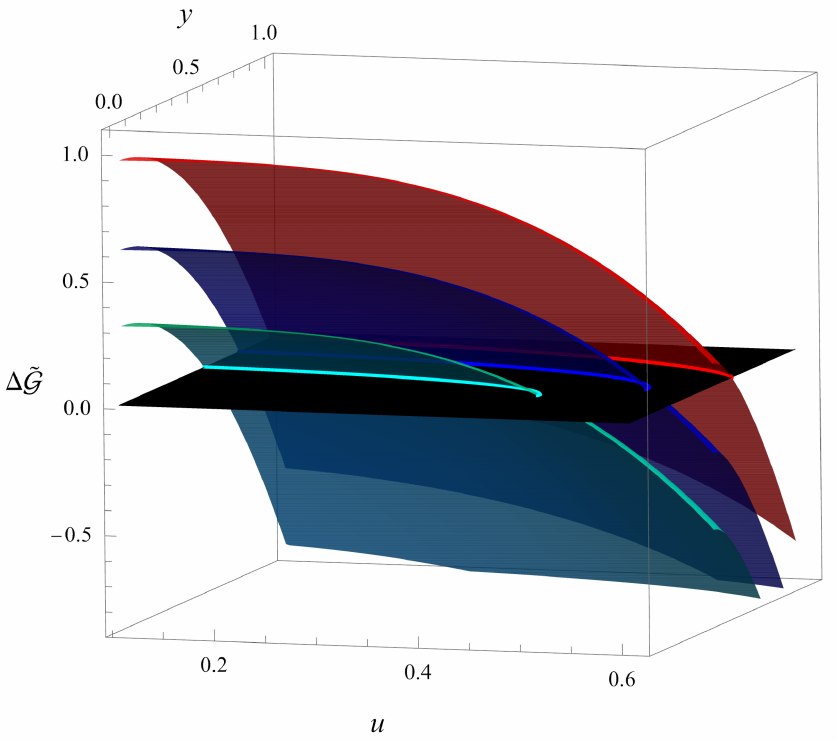}
\caption{ \small Rescaled Gibbs free energy difference $\Delta\mathcal{\Tilde{G}}$ as a function of $y$ and $u$ for $b =0.2$ (red surface), $b=0.8$ (blue surface) and $b = 1.5$ (cyan surface). The black plane indicates $\Delta\mathcal{\Tilde{G}}=0$ surface.}
\label{phasetransition1RCBH3Dplotvaryingflux}
\end{minipage}
\end{figure}

The three-dimensional profile of the rescaled Gibbs free energy difference as a function of the dimensionless variables $y$ and $b$, for different values of the rescaled chemical potential $u$, is demonstrated in Fig.~\ref{phasetransition1RCBH3Dplotvaryingmu}. Similarly, Fig.~\ref{phasetransition1RCBH3Dplotvaryingflux} shows the three-dimensional profile of the rescaled Gibbs free energy difference as a function of $y$ and $u$ for different values of the rescaled magnetic flux $b$. In these figures, only the domain $y>3u^2/2$, corresponding to the thermodynamically favored black hole branch, is considered. Note that for $u=0$ and $b=0$, the phase transition is determined by $r_h=r_0$, corresponding to $y=1$. For $\mu=0$ and nonzero magnetic flux, the coexistence condition reduces to $y=1/\sqrt{1+b^2}$. On the other hand, for $b=0$ and nonzero chemical potential, the coexistence condition is governed by the cubic equation $y^3-y+u^2=0$, whose larger positive root determines the physical phase transition. More generally, the physical coexistence root can be expressed analytically as
\begin{equation}
y_+(u,b)=\frac{2}{\sqrt{3(1+b^2)}}
\cos\left[
\frac{1}{3}\cos^{-1}\left(
-\frac{3\sqrt{3(1+b^2)}}{2}u^2
\right)
\right]\,.
\end{equation}
From these figures, we observe that increasing either $u$ or $b$ reduces the extent of the soliton-favored region in the dimensionless parameter space. For sufficiently large values of these parameters, the coexistence curves terminate, and the black hole phase becomes thermodynamically favored throughout its existence domain. At this point, it is worth emphasizing that the dimensionless magnetic flux $b$ and the compactification length $L_s$ are related through the soliton periodicity.
Consequently, varying $b$ in the dimensionless phase diagram implicitly corresponds to varying the compactification length. 

\begin{figure}[htbp]
\centering
\includegraphics[width=0.6\linewidth]{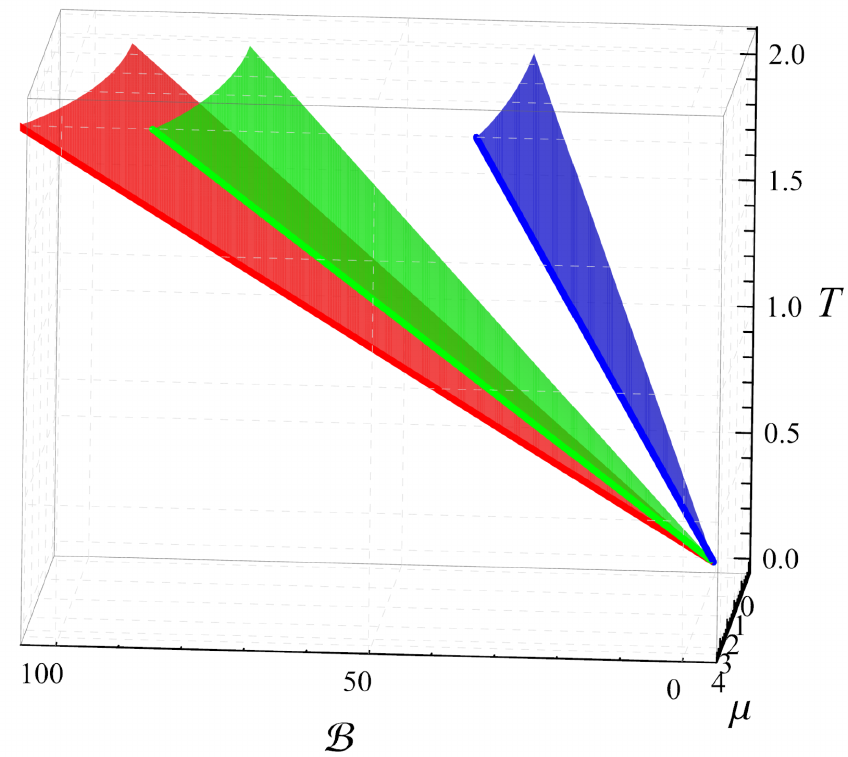}
 \caption{\small Coexistence surfaces in three-dimensional parameter space $(T,\mu,\mathcal{B}$) for various values of spatial periodicity $L_s$. Here the red, green, and blue surfaces correspond to $L_s = 1$, $2$, and $3$, respectively. The solid curves represent the termination boundaries of the coexistence surfaces, where the coexistence temperature coincides with the minimum black hole temperature $T_{\min}$. Within the common existence domain of the two configurations, the soliton (black hole) phase is thermodynamically favored for magnetic flux values above (below) the corresponding coexistence surface. }
\label{3Dphasediagram1Rcharge}
\end{figure}

It is also instructive to see how the structure of the coexistence surface behaves in the space of original dimensional parameters of the model $(T,~\mu,~\mathcal{B})$. This is shown in Fig.~\ref{3Dphasediagram1Rcharge}. Each coexistence surface separates the thermodynamically favored black hole and soliton phases for a given value of the compactification length $L_s$. At fixed $T$ and $\mu$, the region towards larger magnetic flux corresponds to the soliton-favored phase, whereas the region towards smaller magnetic flux corresponds to the black hole-favored phase, provided both configurations exist. Equivalently, at fixed $\mu$ and $\mathcal{B}$, the soliton phase is favored at lower $T$ and the black hole phase at higher $T$. Interestingly, increasing $L_s$ shifts the coexistence surface towards smaller values of $\mathcal{B}$, thereby enlarging the soliton-favored region in the thermodynamic parameter space.

\section{2R-charge solutions and their thermodynamics} 
\label{2RCBH}
In this section, we study the 2R-charged hairy black hole and soliton solutions within the EMS gravity framework. This model arises as a consistent truncation of $\mathcal{N}=8$ supergravity on $AdS_5 \times S^5$ in which one of the three $U(1)$ R-charges inside the $SO(6)$ R-symmetry is set to zero, and the remaining two are identified as equal (so that the two active $U(1)$ gauge fields carry equal R-charges). Further details of this gravity model can be found in~\cite{DeWolfe:2012uv}. For the 2R-charged model, the scalar potential and gauge kinetic function take the form
\begin{eqnarray}
V(\phi) & = & - \left( 8e^{\phi/\sqrt{6}} + 4e^{-\sqrt{2/3}\,\phi} \right), \nonumber\\
f(\phi) & = &  e^{\sqrt{2/3}\,\phi}\,.
\label{scalarpotandgaugekineticfunc2RCBH}
\end{eqnarray}

\subsection{2R-charged black hole solution and its thermodynamics}
For the field \textit{Ans\"atze} discussed in (\ref{ansartz1RCBH}), the 2R-charged black hole solution is given by\cite{DeWolfe:2010he}
\begin{eqnarray}
& & A_b(r) = \ln(r)+\frac{1}{3}\ln\!\left(1+\frac{q_b^2}{r^2}\right),
\qquad
B_b(r) = -\ln(r)-\frac{2}{3}\ln\!\left(1+\frac{q_b^2}{r^2}\right),\nonumber \\
& & h_b(r) = 1-\frac{(r_h^2+q_b^2)^2}
{(r^2+q_b^2)^2},
\qquad
\mathcal{A}_t(r)=\sqrt{2}\,q_b
\left(1-\frac{r_h^2+q_b^2}{r^2+q_b^2}\right),\nonumber \\
& & \phi_b(r) = \sqrt{\frac{2}{3}}\,
\ln\!\left(1+\frac{q_b^2}{r^2}\right)\,, \qquad V_b(r)=-\frac{4 \left(2 q_b^2 + 3 r^2\right)}{ \left(q_b^2 r + r^3\right)^{2/3}}\,, \nonumber \\
& & f_b(r) = \left(1 + \frac{q_b^2}{r^2}\right)^{2/3}\,.
\label{2RCBHeq}    
\end{eqnarray}
The $U(1)$ R-charge chemical potential obtained from the boundary expansion of the gauge field and the total charge of the black hole are
\begin{eqnarray}
& & \mu = \sqrt{2} q_b\,,\nonumber\\
& & Q = \frac{L_b V_2}{16 \pi G_5}\left(2r_h^2 \mu + \mu^3\right)\,. 
\end{eqnarray}
Similarly, the temperature and entropy of the 2R-charged black hole are given by
\begin{eqnarray}
& & T = \frac{r_h}{\pi}\,,\nonumber\\
& & S = \frac{L_b V_2}{8 G_5} \left(2 r_h^3 + r_h \mu^2\right)\,.  
\end{eqnarray}  
Here, one can clearly observe interesting differences between the 1R-and 2R-charged black hole solutions. In particular, unlike the 1R-charged case, which exists only above a minimum temperature, the 2R-charged black hole solution exists at all temperatures, irrespective of the chemical potential. In this case, the temperature is independent of the chemical potential, which can take any finite value without restriction.

The various terms of the regularized action (\ref{countertermn1D51RCBH}) are now given by
\begin{eqnarray}
    S_{EMS}^b &=& \left. \frac{\beta_b L_b V_2}{16 \pi G_5}\left[ -\frac{24 r^6 + 28 r^4 \mu^2 + 8 r_h^4 \mu^2 + 10 r^2 \mu^4 + 8 r_h^2 \mu^4 + 3 \mu^6}{6 \left(2 r^2 + \mu^2\right)}\right]\right|_{r=r_h}^{r=\xi}\,,\nonumber \\
    S_{GH}^{b} &=& \frac{\beta_b L_b V_2}{16 \pi G_5}\left[-4r_h^4 - 4r_h^2\mu^2 - \frac{\mu^4}{3} + \frac{16\mu^2\xi^2}{3} + 8\xi^4\right]\,,\nonumber \\
    S_{BK}^{b} &=& \frac{\beta_b L_b V_2}{16 \pi G_5}\left[3r_h^4 + 3r_h^2\mu^2 + \frac{5\mu^4}{12} - 4\mu^2\xi^2 - 6\xi^4\right]\,,\nonumber \\
    S_{SCT}^{b} &=&  \frac{\beta_b L_b V_2}{16  \pi G_5}\left[-\frac{\mu^4}{6}\right]\,.\label{2RCBHAction} 
\end{eqnarray}
The renormalized action is
\begin{eqnarray}
& & S^{b}_{ren} =\frac{\beta_b L_b V_2}{64 \pi G_5} (2r_h^2 + \mu^2)^2.
\end{eqnarray}
From the above expressions, we get the renormalized free energy $\mathcal{G}_b = -S^{b}_{ren}$/$\beta_b$ of the 2R-charged black hole as
\begin{eqnarray}
& & \mathcal{G}_b = - \frac{ L_b V_2}{64 \pi G_5} (2r_h^2 + \mu^2)^2\,.
\end{eqnarray}
The mass of the 2R-charged black hole can be obtained from the $tt$ component of the stress-energy tensor and is given by 
\begin{eqnarray}
& & M_b = \frac{3 L_b V_2}{64 \pi  G_5}\left(2 r_h^2+\mu^2\right)^2.
\end{eqnarray}
One can explicitly check that the above Gibbs free energy satisfies the thermodynamic identity, $\mathcal{G}_b = M_b - T S - \mu\, Q$, as well as the differential first law of thermodynamics.  Similarly, the pressure extracted from the spatial components of the stress-energy tensor $T_{\mu\nu}$ satisfies the thermodynamic relation, $\mathcal{G}_b= - P_b$, providing a nontrivial consistency check of the thermodynamic analysis for the 2RCBH solutions.

\begin{figure}[htbp]
\centering
\begin{minipage}[t]{0.48\linewidth}
\centering
\includegraphics[width=\linewidth]{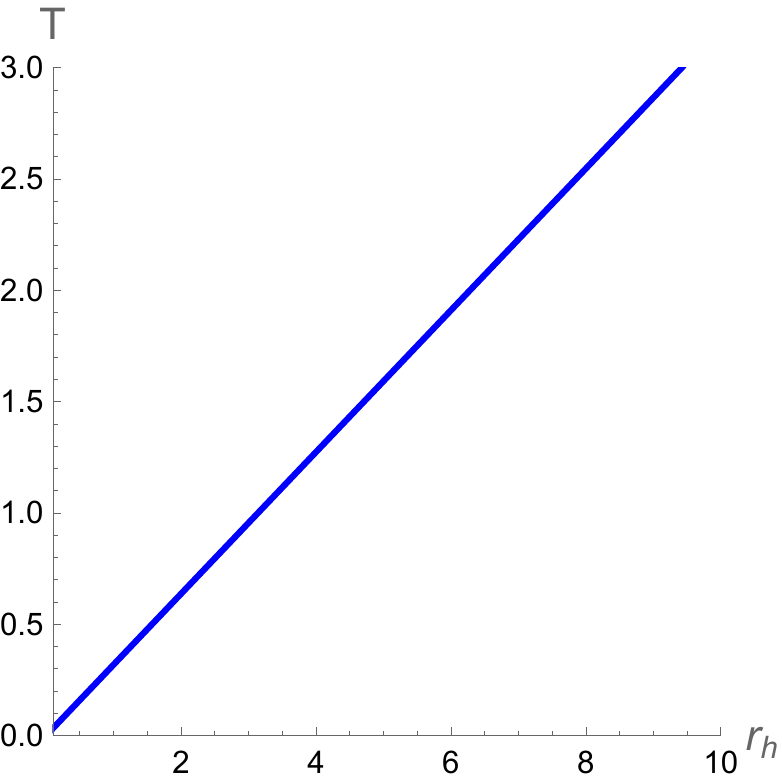}
\caption{\small Hawking temperature $T$ as a function of horizon radius $r_h$ at any finite value of chemical potential for the 2R-charged black hole. Here $G_5 = 1$ is used.}
\label{rhvsTemp2RBH}
\end{minipage}
\hfill
\begin{minipage}[t]{0.48\linewidth}
\centering
\includegraphics[width=\linewidth]{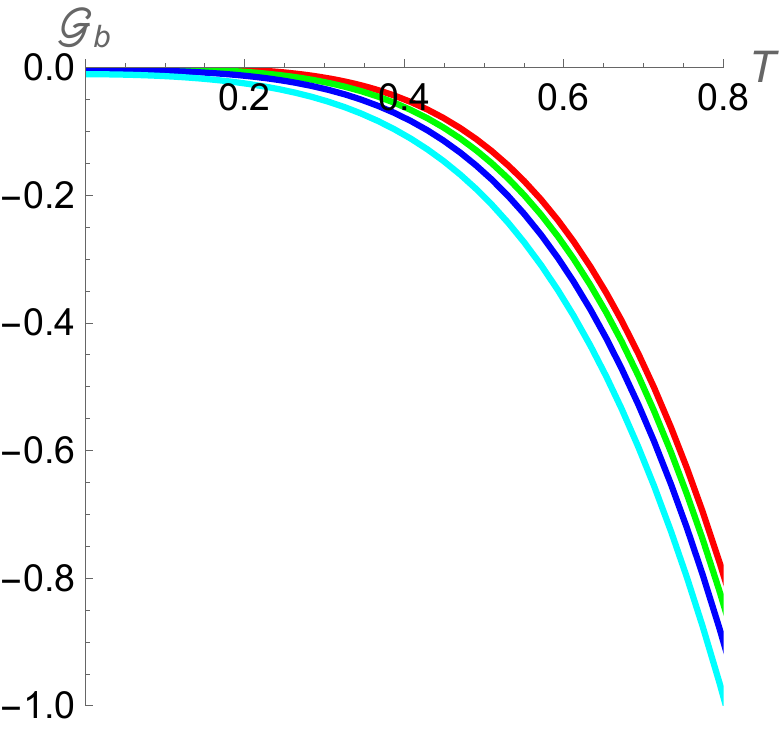}
\caption{\small Gibbs free energy $\mathcal{G}_b$ of the 2R-charged black hole as a function of temperature $T$ for different values of chemical potential. Here $G_5=1$ and $V_2=1$ are used. Red, green, blue and cyan curves correspond to $\mu = 0$, $0.6$, $0.9$, and $1.2$, respectively. }
\label{Tempvsfreeenergy2RBH}
\end{minipage}
\end{figure}

The thermodynamic phase structure of the 2R-charged black hole is illustrated in Figs.~\ref{rhvsTemp2RBH} and \ref{Tempvsfreeenergy2RBH}. Unlike the 1R-charged case, the 2R-charged black hole exhibits a single thermodynamically stable branch with positive specific heat at all temperatures. In particular, the specific heat at fixed chemical potential and the isothermal charge susceptibility are given by
\begin{eqnarray}
C_\mu &=& T\left(\frac{\partial S}{\partial T}\right)_\mu
= \frac{\pi L_b V_2 T}{8G_5}
\left(6\pi^2 T^2+\mu^2\right)\,, \nonumber \\
\chi_T &=& \left(\frac{\partial Q}{\partial \mu}\right)_T
= \frac{L_b V_2}{16\pi G_5}
\left(2\pi^2 T^2+3\mu^2\right)\,.
\label{2RCBHstability}
\end{eqnarray}
It is evident from the above expressions that both the specific
heat and the charge susceptibility are positive throughout the
finite-temperature parameter space, irrespective of the value
of the chemical potential. Moreover, neither of these quantities
exhibits any divergence at finite temperature and chemical
potential. This is in contrast to the 1RCBH model, where the
existence of two distinct black hole branches leads to different
thermodynamic stability properties. In the present case, there
exists a unique black hole branch for all positive temperatures
and finite chemical potentials, which is stable against thermal
and electric charge fluctuations. The  Gibbs free energy behavior of this branch is shown in Fig.~\ref{Tempvsfreeenergy2RBH}. We observe that the Gibbs free energy remains negative throughout the branch, indicating that the black hole phase is thermodynamically favored at all temperatures.

\subsection{2R-charged soliton solution and its thermodynamics}
Analogous to the 2R-charged black hole solution, we now present the corresponding 2R-charged soliton solution. The AdS soliton geometry is again obtained from the planar black hole metric by performing a double Wick rotation,
$(t_b \to i x_s,~x_b \to i t_s )$,
along with the analytic continuation of the black hole charge,
$(q_b \to -i q_s)$.  The resulting solitonic geometry retains the form of the metric given in Eq.~(\ref{solitonmet1R}), with various terms specified as follows:
\begin{eqnarray}
& & A_s(r) = \ln(r) + \frac{1}{3} \ln\left(1 - \frac{q_s^2}{r^2}\right), \qquad
B_s(r) = -\ln(r) - \frac{2}{3} \ln\left(1 - \frac{q_s^2}{r^2}\right)\,,\nonumber \\
& & h_s(r) = 1 - \frac{(r_0^2 - q_s^2)^2}{(r^2 - q_s^2)^2},\qquad
\mathcal{A}_s(r) = -\frac{\sqrt{2} q_s \left(r_0^2-q_s^2 \right)}{ r^2-q_s^2} + \sqrt{2} q_s\,,\nonumber\\
& & \phi_s(r) = \sqrt{\frac{2}{3}} \ln\left(1 - \frac{q_s^2}{r^2}\right),\qquad
V_s(r) = \frac{8 q_s^2 - 12 r^2}{(-q_s^2 r + r^3)^{2/3}}\,,\nonumber \\
& & f_s(r) = \left(1 - \frac{q_s^2}{r^2}\right)^{2/3}\,.
\label{2RCsolitonsol}
\end{eqnarray}
The above soliton geometry likewise satisfies the equations of motion of the EMS gravity system with the gauge kinetic function and scalar potential specified above. The regularity of the spacetime at $r = r_0$ requires that the spatial coordinate $x_s$ be periodic, with periodicity $L_s$ expressed as 
\begin{eqnarray}
& & L_s = \frac{4 \pi e^{B(r_0)}}{e^{A(r_0)}h'(r_0)} = \frac{\pi}{r_0}\,.
\end{eqnarray}
Similarly, the net magnetic flux takes the form
\begin{eqnarray}
& & \mathcal{B} = \int \mathcal{A}_s(r=\infty) dx_s = \sqrt{2} q_s L_s\,.
\end{eqnarray}
Upon substituting the 2R-charged soliton solution into Eq.~(\ref{countertermn1D51RCBH}), the various contributions to the regularized action are found to be
\begin{eqnarray}
S_{EMS}^s &=& \frac{\beta_s L_s V_2}{16 \pi G_5}\left.\Big[ \frac{-24 r^6 + 4 \left(7 r^4 + 2 r_0^4\right) \mathcal{B}^2 - 2 \left(5 r^2 + 4 r_0^2\right) \mathcal{B}^4 + 3 \mathcal{B}^6}{6 \left(2 r^2 - \mathcal{B}^2\right)}\Big]\right|_{r=r_0}^{r=\xi}\,,\nonumber\\
S_{GH}^s &=& \frac{\beta_s L_s V_2}{16 \pi G_5}\Big[-4 r_0^4  + 4 r_0^2 \mathcal{B}^2 - \frac{\mathcal{B}^4}{3} - \frac{16 \mathcal{B}^2}{3}\xi^2+ 8 \xi^4\Big]\,,\nonumber\\
S_{BK}^s &=& \frac{\beta_s L_s V_2}{16 \pi G_5}\Big[3 r_0^4  - 3 r_0^2 \mathcal{B}^2  + \frac{5 \mathcal{B}^4}{12}+ 4 \mathcal{B}^2 \xi^2 - 6 \xi^4\Big]\,,\nonumber\\
S_{SCT}^s &=& \frac{\beta_s L_s V_2}{16 \pi G_5}\Big[-\frac{\mathcal{B}^4}{6}\Big]\,.
\label{solitonactions}
\end{eqnarray}
Upon adding these terms, the UV divergences cancel, yielding the following regularized soliton action $S_{ren}^s$ 
\begin{eqnarray}
& & S_{ren}^s = \frac{\beta_s L_s V_2}{64 \pi G_5}\left(2 r_0^2 - \mathcal{B}^2\right)^2\,.
\end{eqnarray}    
The renormalized Gibbs free energy of the 2R-charged AdS soliton is then given by 
\begin{eqnarray}
& & \mathcal{G}_s = - \frac{ L_s V_2}{64 \pi G_5}\left(2 r_0^2 - \mathcal{B}^2\right)^2\,.
\label{gibbsenergy2Rsoliton}
\end{eqnarray}
One can further obtain the mass from the $tt$ component of the stress-energy tensor. This gives 
\begin{eqnarray}
& & M_s = -\frac{L_s V_2}{64 \pi G_5}\left(2 r_0^2 - \mathcal{B}^2\right)^2\,.
\end{eqnarray}
As expected, the energy of the 2R-charged soliton turns out to be negative and is in agreement with Eq.~(\ref{gibbsenergy2Rsoliton}), i.e., $\mathcal{G}_s=M_s$. One can also observe that the energy of the 2R-charged black hole with respect to the corresponding soliton, $\Delta M = M_b - M_s$, is always positive, further satisfying the Horowitz-Myers conjecture in the present setup.

\subsection{Phase transition between 2R-charged black hole and soliton}
Now we discuss the phase transition between the 2R-charged black hole and soliton solutions. For this purpose, we again impose equal temporal and spatial periodicities, i.e., $\beta_b = \beta_s$ and $L_b = L_s$. The Gibbs free energy difference $\Delta\mathcal{G}$ between the 2R-charged black hole and soliton is given by
\begin{eqnarray}
& & \Delta\mathcal{G} = \frac{ L_b V_2}{64 \pi G_5}\Bigg[\left(2 r_0^2 - \mathcal{B}^2\right)^2- (2r_h^2 + \mu^2)^2 \Bigg].
\label{freeenergydiff2RCBH}
\end{eqnarray}
From the above expression, we observe that the free energy difference would change sign depending on the parameters involved in the expression. When $\Delta\mathcal{G} > 0$, the soliton phase dominates the phase space, whereas for $\Delta\mathcal{G} < 0$, the stable black hole is thermodynamically favored. 

To analyze the phase diagram, we rescale the Gibbs free energy difference using the same parametrization as in Eq.~(\ref{eq:dimensionlessvariables1RCBH}). The rescaled
Gibbs free energy difference is given by
\begin{eqnarray}
\Delta\mathcal{\Tilde{G}}
&=& \frac{64\pi G_5}{L_b V_2 r_0^4}
\Delta\mathcal{G} \nonumber \\
&=& (2-b^2)^2-(2y+u^2)^2\,.
\label{eq:rescaledgibbsfreeenergy2RCBH}
\end{eqnarray}
Accordingly, the coexistence condition is given by $2y+u^2=|2-b^2|$. Although this condition admits two mathematical branches, not both of them correspond to physically admissible gravitational configurations.
In particular, the regularity of the soliton geometry requires $r_0^2>q_s^2$ (see Eq.~(\ref{2RCsolitonsol})), which, in terms of the dimensionless magnetic flux, translates into $b^2<2$. Consequently,
the physical coexistence surface is given by
\begin{equation}
y_c=1-\frac{b^2+u^2}{2}\,,
\label{eq:coexistencecondition2RCBH}
\end{equation}
with $y_c>0$. Therefore, thermodynamic coexistence between the black hole and soliton configurations is possible
provided that $b^2+u^2<2$. For a given combination of $u$ and $b$ satisfying this condition, the soliton phase is
thermodynamically favored for $0<y<y_c$, whereas the black hole phase is favored for $y>y_c$. For $b^2+u^2\geq 2$, the black hole phase remains thermodynamically favored
throughout its finite-temperature existence domain.

\begin{figure}[htbp]
\centering
\begin{minipage}[t]{0.48\linewidth}
\centering
\includegraphics[width=\linewidth]{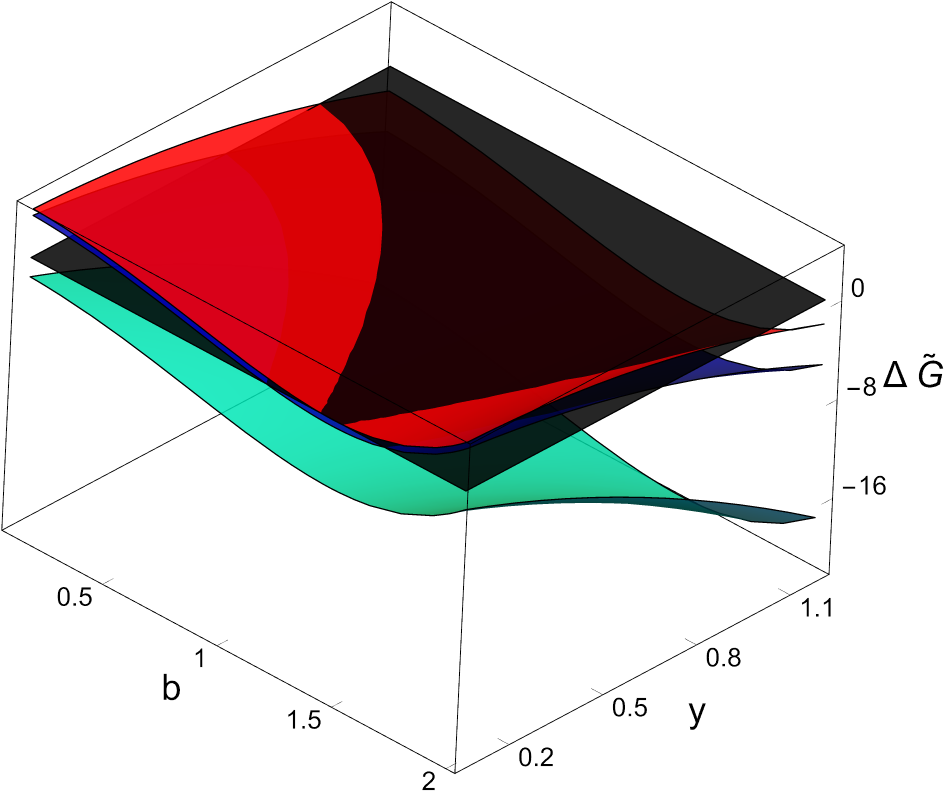}
\caption{ \small Rescaled Gibbs free energy difference $\Delta\mathcal{\Tilde{G}}$ as a function of $y$ and $b$ for $u =0.2$ (red surface), $u=0.8$ (blue surface) and $u = 1.5$ (cyan surface). The black plane indicates $\Delta\mathcal{\Tilde{G}}=0$ surface.}
\label{phasetransition2RCBH3Dplotdiffvalsmu}
\end{minipage}
\hfill
\begin{minipage}[t]{0.48\linewidth}
\centering
\includegraphics[width=\linewidth]{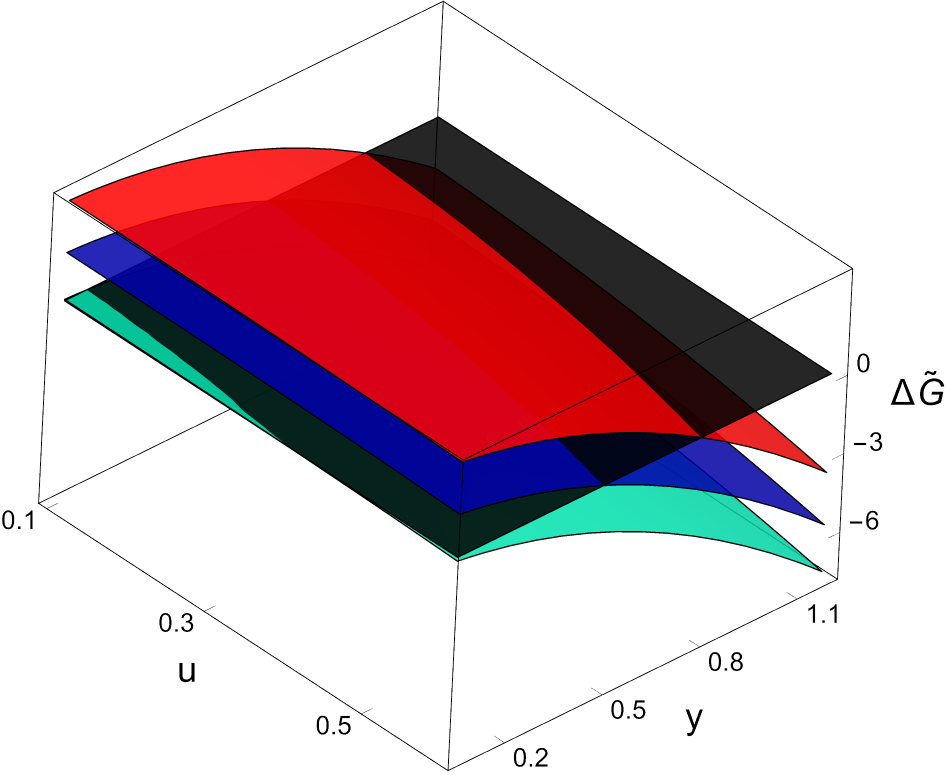}
\caption{ \small Rescaled Gibbs free energy difference $\Delta\mathcal{\Tilde{G}}$ as a function of $y$ and $u$ for $b =0.2$ (red surface), $b=0.8$ (blue surface) and $b = 1.5$ (cyan surface). The black plane indicates $\Delta\mathcal{\Tilde{G}}=0$ surface.}
\label{phasetransition2RCBH3Dplotdiffvalsflux}
\end{minipage}
\end{figure}

To further illustrate the phase structure, Figs.~\ref{phasetransition2RCBH3Dplotdiffvalsmu} and \ref{phasetransition2RCBH3Dplotdiffvalsflux} show the three-dimensional profiles of the rescaled Gibbs free energy difference for various values of $u$ and $b$, respectively. The black surface represents the phase boundary, where the Gibbs free energy difference vanishes. Points above this surface correspond to the soliton-favored phase, for which $\Delta\mathcal{\Tilde{G}}>0$, whereas points below it correspond to the black hole-favored phase, for which $\Delta\mathcal{\Tilde{G}}<0$. We observe that increasing either $u$ or $b$ reduces the extent of the soliton-favored
region in the dimensionless parameter space. For sufficiently large values of these parameters, the coexistence curves
terminate, and the black hole phase becomes thermodynamically favored throughout its finite-temperature existence domain. 

\begin{figure}[htbp]
\centering
\begin{minipage}[t]{0.48\linewidth}
\centering
\includegraphics[width=\linewidth]{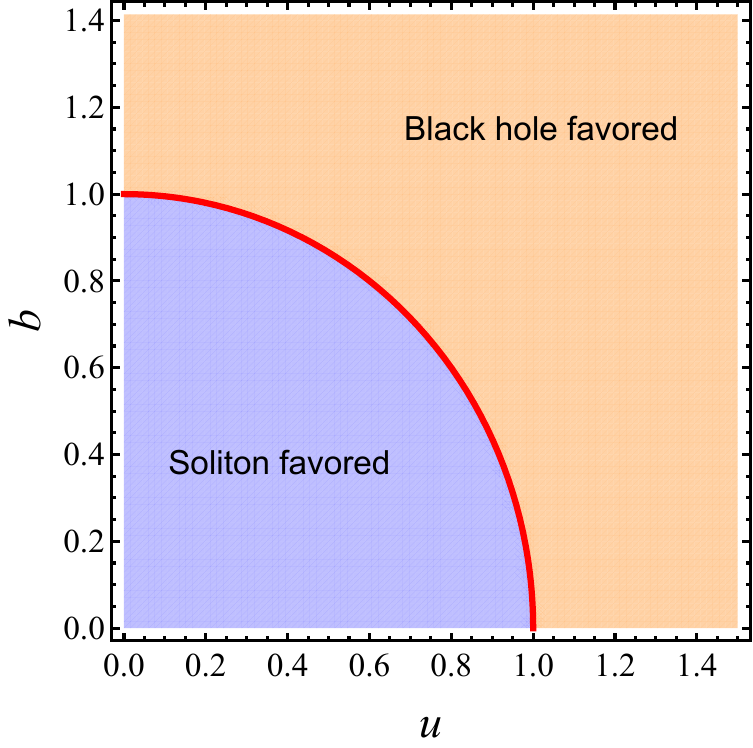}
\caption{ \small Phase transition line separating the  2R charged black hole and soliton phases. The blue region corresponds to the soliton favored phase, while the orange region corresponds to the black hole favored phase. Here $y=0.5$ is used. }
\label{phasetransline2RCBH}
\end{minipage}
\hfill
\begin{minipage}[t]{0.48\linewidth}
\centering
\includegraphics[width=\linewidth]{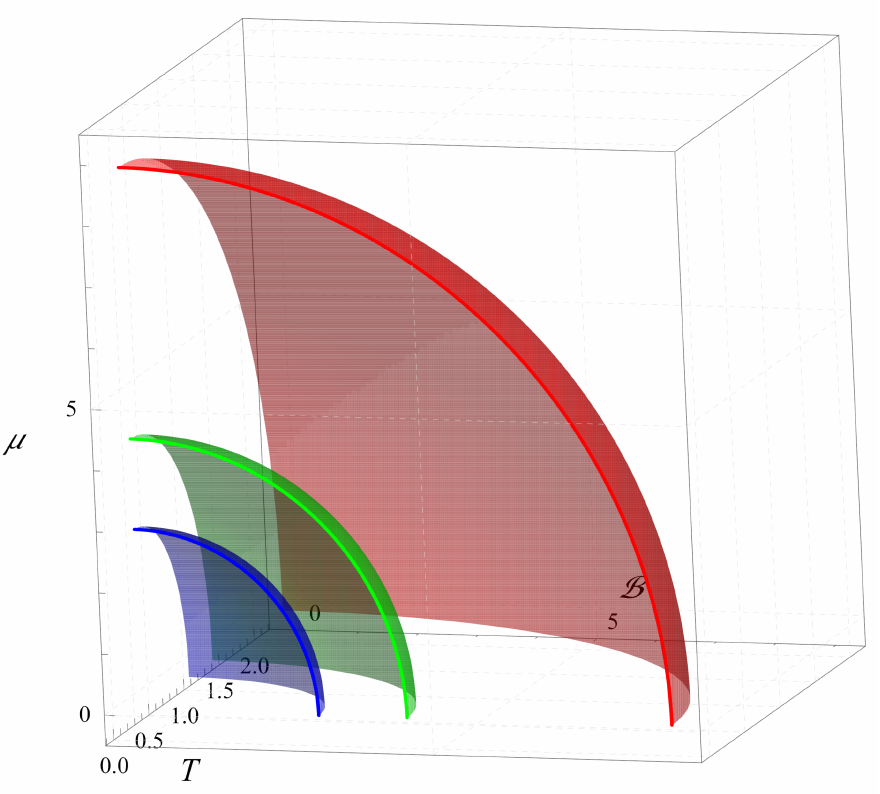}
 \caption{\small Coexistence surfaces in the three-dimensional parameter space of $(T,\mu,\mathcal{B}$) for various values of spatial periodicity $L_s$. Here, red, green, and blue surfaces correspond to $L_s = 0.5$, $1$, and $1.5$, respectively.  }
\label{coexistence2RCBH}
\end{minipage}
\end{figure}

The phase boundary in the $(u,b)$ parameter space for a fixed value of $y$ is particularly simple in the present
model and is described by the circular curve
\begin{equation}
u^2+b^2=2(1-y)\,.
\label{eq:phasetransline2RCBH}
\end{equation}
For illustration, we show the phase diagram corresponding to $y=0.5$ in Fig.~\ref{phasetransline2RCBH}. The region
inside the circular boundary corresponds to the soliton-favored phase, whereas the region outside it corresponds to the black hole-favored phase, subject to
the physical restriction on the soliton configuration. As $y$ increases, the radius of the coexistence curve
decreases, and the soliton-favored region eventually disappears at $y=1$.


For completeness, we have further analyzed the coexistence surfaces in the $(T,\mu,\mathcal{B})$ parameter space for different values of the spatial periodicity $L_s$. This is shown in Fig.~\ref{coexistence2RCBH}. Unlike the 1RCBH model, the coexistence surfaces in the present case have a particularly simple ellipsoidal structure, with the chemical potential and magnetic flux entering the coexistence condition symmetrically through the combination $\mu^2+\mathcal{B}^2$. In particular, the coexistence surface is simply given by 
\begin{equation}
2\pi^2 T^2+\mu^2+\mathcal{B}^2
=\frac{2\pi^2}{L_s^2}\,.
\label{eq:coexistencesurface2RCBH}
\end{equation}
For a given value of $L_s$, the region enclosed by the coexistence surface corresponds to the soliton-favored phase, whereas the exterior region corresponds to the black hole-favored phase. We observe that increasing $L_s$ reduces both the critical temperature and the extent of the coexistence surface in the $(\mu,\mathcal{B})$ plane, thereby suppressing the soliton-favored region. Interestingly, in contrast to the 1RCBH model, where the termination of the coexistence surface is associated with the merger of the large and small black hole branches at a finite temperature, the coexistence surfaces in the present model terminate in the zero-temperature limit, along the circular boundary $\mu^2+\mathcal{B}^2=2\pi^2/L_s^2$. These results highlight the distinct thermodynamic phase structures of
the one- and two-R-charge models, despite the similarities in their underlying gravitational constructions.

\section{Analytic bottom-up holographic QCD model and its thermodynamics}
\label{bottomupmodel}
In this section, we turn our attention to the phase transition between the black hole and soliton configurations within a bottom-up holographic EMS framework.  As mentioned in the Introduction, bottom-up holographic constructions are highly suitable for capturing important features of QCD from the gauge/gravity duality, and therefore, it is interesting to analyze the phase transition between the black hole and soliton phases in bottom-up models as well. 

Here, we consider the bottom-up holographic QCD model of \cite{Dudal:2017max,Bohra:2019ebj}, where a general solution to the EMS gravity action (\ref{EMSAction}) was provided. The model is constructed using the potential reconstruction method, in which the scalar potential is determined self-consistently from the equations of motion \cite{Mahapatra:2018gig,Arefeva:2018hyo,Arefeva:2020byn,Mahapatra:2020wym,Priyadarshinee:2021rch}. Such types of bottom-up models provide a flexible framework for studying strongly coupled field theories through gauge/gravity duality, allowing nontrivial scalar dynamics and gauge-field effects to be incorporated while retaining sufficient analytic control over the gravitational solutions and their thermodynamic properties. In particular, they offer a useful setting for investigating finite-temperature and finite-density phenomena relevant to QCD. An interesting extension of this framework is to consider AdS soliton solutions alongside black holes. While black holes are generally associated with deconfined phases in the dual field theory, AdS solitons provide gravitational descriptions of confined phases. Their coexistence within the same EMS framework therefore allows us to investigate the competition between confined and deconfined phases and the phase transitions connecting them. The construction of soliton solutions, together with a comparative analysis of their thermodynamic properties and those of black holes, may therefore uncover features of the phase structure that remain inaccessible when considering charged black holes alone in this setup.

\subsection{Charged hairy AdS black hole and its thermodynamics}
Let us first discuss the black hole solution. More details of this solution can be found in \cite{Dudal:2017max}. For the following  \textit{Ans\"atze} for the metric, scalar, and gauge fields,
\begin{eqnarray}
& & ds_b^2 = \frac{ e^{2A_b(z)}}{z^2} \left[ -g_b(z)dt_b^2 + \frac{dz^2}{g_b(z)} + dx_b^2 + \sum_{i=2}^{3} dx_i^2\right]\nonumber, \\
& & \mathcal{A}_M = \mathcal{A}_t(z) dt_b + \mathcal{A}_{x_b} d x_b, \quad \phi = \phi(z)\,,
\label{chargedbhmetric}
\end{eqnarray}
One gets the following planar black hole solution:
\begin{eqnarray}
&& A_b(z) = -a z^2\,,~~~f(z) = e^{-c z^2 - A_b(z)}\,,~~ \mathcal{A}_t(z) = q_b \left(\frac{e^{c  z_h^2}-e^{c z^2}}{2 c}\right),\nonumber\\
& & \phi(z) = \frac{\sqrt{3}}{2}  \Bigg[2 z \sqrt{a (3 + 2 a z^2)} + 3 \sqrt{2} \tanh^{-1}\left(  \sqrt{\frac{2a z^2}{3 + 2 a z^2}}\right)\Bigg],\nonumber\\
& & g_b(z) =
1 - \frac{C_b \left( 1 + e^{3az^2}(-1 + 3az^2) \right)}{18a^2} \nonumber\\
& & + \frac{q_b^2}{36c} \left[ \frac{-1 + e^{3az^2}(1 - 3az^2)}{a^2} + \frac{9 \left( 1 + e^{(3a+c)z^2}\big(-1 + (3a+c)z^2\big) \right)}{(3a+c)^2} \right],\nonumber\\
& & V_b(z) = -3z^2 g_b e^{-2A_b} \left[ A_b'' + A_b'\left(3A_b' - \frac{6}{z} + \frac{3g_b'}{2g_b}\right) - \frac{1}{z}\left(-\frac{4}{z} + \frac{3g_b'}{2g_b}\right) + \frac{g_b''}{6g_b} \right],
\label{planarbhsolintermsofq}
\end{eqnarray}
where $C_b$ is an integration constant given by
\begin{eqnarray}
& & C_b = \frac{18a^2}{1 + e^{3az_h^2}(-1 + 3az_h^2)} \nonumber\\
& &\times\left[ 1 + \frac{q_b^2}{36c} \left( \frac{-1 + e^{3az_h^2}(1 - 3az_h^2)}{a^2} + \frac{9 \left( 1 + e^{(3a+c)z_h^2}\big(-1 + (3a+c)z_h^2\big) \right)}{(3a+c)^2} \right) \right].
\label{Cbexpression}
\end{eqnarray}
Here $A_b(z)$ is the scale factor. As in the previous sections, we take the spatial coordinate $x_b$ to be compact, i.e., $0 \leq x_b \leq L_b$, whereas other spatial coordinates $x_i$ are taken to be noncompact. Here $z$ is the inverse radial coordinate that ranges from $z = 0$ (asymptotic boundary) to $z = z_h$ (horizon radius). Only the temporal component of the gauge field $\mathcal{A}_t$ depends on the inverse radial coordinate $z$, and the spatial component $\mathcal{A}_{x_b}$ is an arbitrary constant. The scalar field $\phi$ vanishes near the asymptotic boundary, i.e., $\phi \to 0$ as $z \to 0$. The blackening function $g_b(z)$ vanishes at the horizon and goes to unity at the asymptotic boundary.

Here $q_b$ is an integration constant stemming from Maxwell's equation, and is related to the total charge $Q$ of the black hole  
\begin{eqnarray}
& & Q = \frac{L_b V_2}{16 \pi G_5}\left(\frac{q_b}{2}\right)\,. 
\label{Qqrelationbottomup}
\end{eqnarray}
We can similarly obtain the chemical potential $\mu$ by expanding the gauge field $\mathcal{A}_t(z)$ near the asymptotic boundary, and is given as
\begin{eqnarray}
& & \mu = \frac{q_b \left(e^{c z_h^2}-1\right)}{2 c}\,.
\label{chempotentialbottomup}
\end{eqnarray}
It is further related to the charge of the black hole as
\begin{eqnarray}
& & Q = \frac{L_b V_2}{8 \pi G_5}\left(\frac{c \mu}{e^{c z_h^2}-1}\right)\,.
\label{chargedensitybottomup}
\end{eqnarray}

Expanding the scalar field and potential near the asymptotic boundary and rewriting the potential in terms of the scalar field gives
\begin{eqnarray}
& &  V(\phi) = -12 + \frac{m^2 \phi^2}{2} + \dots\,,
\end{eqnarray}
where the scalar field mass $m^2$ satisfies the Breitenlohner-Freedman (BF) bound in AdS spaces, i.e., $m^2 = \Delta(\Delta-4)$, where $\Delta = 3$ is the dimension of the dual operator \cite{Breitenlohner:1982jf}. Also, at the asymptotic boundary, the scalar potential reduces to the value of the cosmological constant expected in five-dimensional AdS spacetime, i.e., $V(z) = -12 = 2 \Lambda$, where $\Lambda$ denotes the negative cosmological constant in five dimensions. Moreover,  the potential is bounded from above by its UV boundary value, thereby satisfying the Gubser criterion for a well-defined boundary theory \cite{Gubser:2000nd}, and the overall matter sector also satisfies the null energy condition \cite{Priyadarshinee:2021rch}.

It is clear from the above expressions that the bulk geometry asymptotes to AdS at the boundary. In addition to that, this form of the scale factor $A_b(z)=-a z^2$ also helps in realizing both confined and deconfined phases in the dual boundary theory, and simultaneously incorporating essential features of QCD, such as Regge trajectories of heavy meson spectra, i.e., the squared mass of the mesons vary linearly with respect to the radial excitation number \cite{Dudal:2017max}.
The constant $c$ can be fixed by matching the holographic meson mass spectrum to that of the lowest-lying heavy meson states \cite{He:2013qq}, giving $c = 1.16\,\text{GeV}^2$.
Similarly, the value of the hairy parameter $a = c/8 \approx 0.15 $ can be fixed by demanding the critical temperature of the Hawking/Page phase transition to be around $270$~MeV at zero chemical potential for the pure glue theory. Although Eq.~(\ref{planarbhsolintermsofq}) describes a black hole solution for any $a$ and $c$, for simplicity, we restrict our subsequent analysis to the choices specified above, as they are particularly relevant for holographic QCD. We have checked that other values of $a$ and $c$ give the same qualitative behavior as far as the phase structure of black hole and soliton is considered in this model.

To compute the temperature of the constructed hairy black hole, we Wick rotate the metric $(t_b \to -i \tau_b)$ to obtain the corresponding Euclidean black hole geometry
\begin{eqnarray}
& & ds_b^2 = \frac{ e^{2A_b(z)}}{z^2} \left[g_b(z)d\tau_b^2 + \frac{dz^2}{g_b(z)} + dx_b^2 + \sum_{i=2}^{3}dx_i^2\right].
\label{euclideanbh}
\end{eqnarray}
Regularity at the horizon $z = z_h$ demands that $\tau_b$ be identified with a period $\beta_b = 1/T$. The Hawking temperature and entropy associated with this black hole are therefore given by
\begin{eqnarray}
& & T= \frac{e^{3az_h^2} z_h^3 \left[ C_b \left(e^{c z_h^2} - 1\right) - 2c\mu^2 \right]}{4\pi \left(e^{c z_h^2} - 1\right)},
\nonumber\\
& & S = \frac{L_b V_2 e^{-3 a z_h^2}}{4 G_5 z_h^3}.
\label{temperatureentropybh}
\end{eqnarray}
Note that in the absence of chemical potential, i.e., for $\mu = 0$, the temperature expression reduces to that of the neutral hairy black hole, as studied in previous work \cite{Mohanty:2026hfg}.

Before proceeding further, we briefly like to discuss the potential reconstruction method and its associated limitations. In particular, the reconstructed potential may acquire an implicit dependence on solution parameters, such as the horizon position $z_h$. This raises the question of whether different black hole solutions correspond to the same underlying EMS theory. We emphasize that the original action~(\ref{EMSAction}) contains no explicit dependence on $z_h$; this parameter enters through the boundary conditions imposed on the equations of motion. Thus, the $z_h$ dependence of the reconstructed potential should be regarded as an on-shell feature of the construction.

Nevertheless, it is desirable that the dependence of $V(\phi)$ on $z_h$ be sufficiently weak for the reconstructed backgrounds to provide a good approximation to solutions of an EMS theory with a fixed scalar potential. We find that the potential profiles corresponding to different parameter values nearly coincide. In particular, at fixed $\phi$, the relative variation of the potential with $z_h$ remains very small over the large parameter range, although ideally it should vanish identically. However, this does not imply that the entire family of solutions is supported by exactly the same scalar potential. The solutions should therefore be regarded as approximate solutions of an EMS theory with a fixed potential.

Despite this limitation, potential reconstruction offers considerable analytical control and flexibility, as seen from the above solution, in constructing holographic backgrounds. It also provides a possible consistent gravitational framework for understanding phenomenological constructions such as soft-wall models \cite{Karch:2006pv}, while offering an alternative to approaches that rely primarily on numerical solutions \cite{DeWolfe:2011ts}. These features make it a useful framework for holographic QCD studies, provided its limitations are properly acknowledged.

We now examine the quasilocal stress-energy tensor and Gibbs free energy of the bottom-up charged hairy black hole using holographic renormalization \cite{Balasubramanian:1999re}. Unlike the 1RCBH and 2RCBH cases, the scalar field introduces additional divergences in the on-shell action, necessitating an appropriate scalar counterterm. We therefore include
\begin{eqnarray}
S_{SCT}^b = \frac{1}{8\pi G_5}\int_{\partial M} \mathrm{d}^4x~\sqrt{-\gamma}~\left(c_1\phi^2\ +c_2\phi^4\right)\,,
\label{countertermbottomup}
\end{eqnarray}
in the total action. Note that here the counterterm $\phi^2$ is sufficient to remove all divergences. The additional $\phi^4$ contribution remains finite and hence is not constrained by the requirement of divergence cancellation. Consequently, the coefficient $c_2$ is fixed by an independent prescription: we choose it such that the conserved mass calculated from the renormalized boundary stress-tensor coincides with the mass inferred from the $z^4$ coefficient in the near-boundary expansion of $g_b(z)$. The same prescription is applied to the corresponding hairy soliton solution later on. Importantly, for black hole and soliton configurations with matched boundary geometries and scalar sources, the contribution proportional to $c_2$ is identical in their respective renormalized actions. Accordingly, it drops out when taking the difference of the two actions and leaves the phase transition criterion unchanged.

The resulting renormalized Gibbs free energy, obtained from the regularized on-shell action, is given by
\begin{eqnarray}
& & \mathcal{G}_b =
-\frac{L_b V_2 C_b}{64 \pi G_5 }\,,
\label{blackholefreeenergy}
\end{eqnarray}
with $C_b$ given in Eq.~(\ref{Cbexpression}). From the corresponding stress-energy tensor 
\begin{eqnarray}
& & T_{\mu\nu} = \frac{1}{8 \pi G_5} \Bigg[ \Theta \gamma_{\mu\nu} - \Theta_{\mu\nu}- 3 \gamma_{\mu\nu} + \gamma_{\mu\nu}\left(c_1 \phi^2 + c_2 \phi^4\right)\Bigg]\,,
\label{stresstensorbh}
\end{eqnarray}
we can further compute the mass of the charged hairy black hole. Explicitly, we have
\begin{eqnarray}
& & M_b =
\frac{3 L_b V_2 C_b}{64 \pi G_5 } \,.
\label{massBHbottomup}
\end{eqnarray}
As expected, the Gibbs free energy calculated from gravitational calculations matches the thermodynamic relation, $\mathcal{G}_b = M_b - T S- \mu Q$. Furthermore, the pressure $P_b$ extracted from the spatial components of the stress-energy tensor $T_{\mu\nu}$ also satisfies the standard thermodynamic relation, $\mathcal{G}_b = -P_b$. These show the consistency of the obtained thermodynamic expressions in the present bottom-up hairy black hole solution. Furthermore, in the absence of chemical potential,  all thermodynamic quantities smoothly reduce to those of the neutral hairy black hole discussed in \cite{Mohanty:2026hfg}. In addition, taking $a\rightarrow 0$ recovers the planar RN-AdS black hole solution, providing a further check of the consistency of the model.

Unfortunately, unlike the 1RCBH and 2RCBH models, the Gibbs free energy in the present case does not satisfy the differential first law relation, i.e., $d\mathcal{G} = - SdT-Qd\mu$. It is well known that the scalar field can introduce additional terms into the conventional first law, as discussed in \cite{Liu:2013gja, Lu:2014maa}. For the present model, the observed deviation may be associated with the weak dependence of the reconstructed scalar potential on the horizon parameter, as mentioned earlier. This issue has been discussed more thoroughly in \cite{Mohanty:2026hfg}. Nevertheless, the free energy and mass expressions satisfy the thermodynamic identity, while the pressure fulfills the corresponding consistency relation. These results provide useful consistency checks of the thermodynamic quantities obtained above.

\begin{figure}[htbp]
\centering
\begin{minipage}[t]{0.48\linewidth}
\centering
\includegraphics[width=\linewidth]{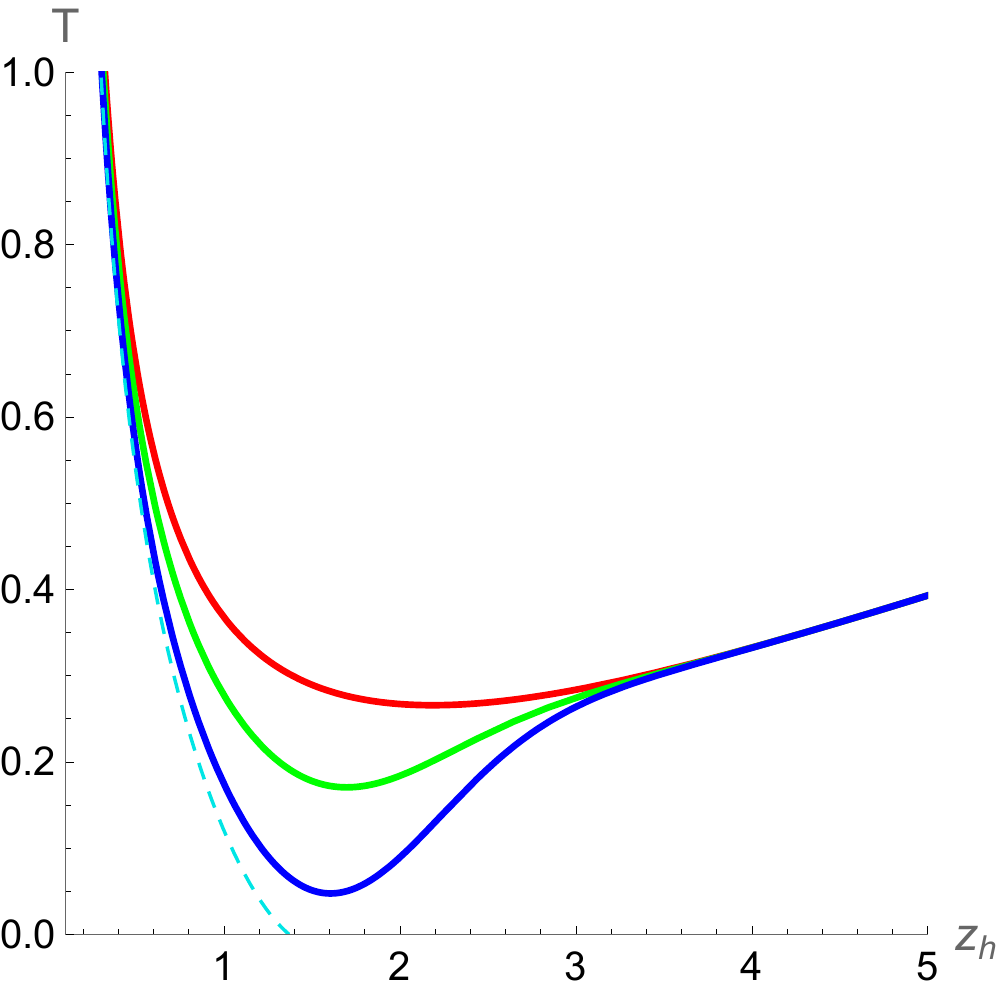}
\caption{\small Hawking temperature $T$ as a function of black hole horizon radius $z_h$ for various values of chemical potential $\mu$. Red, green, blue, and cyan curves correspond to $\mu = 0$, $1.3$,  $1.9$, and $2.15$, respectively. }
\label{tempVhorizonradiusbottomup}
\end{minipage}
\hfill
\begin{minipage}[t]{0.48\linewidth}
\centering
\includegraphics[width=\linewidth]{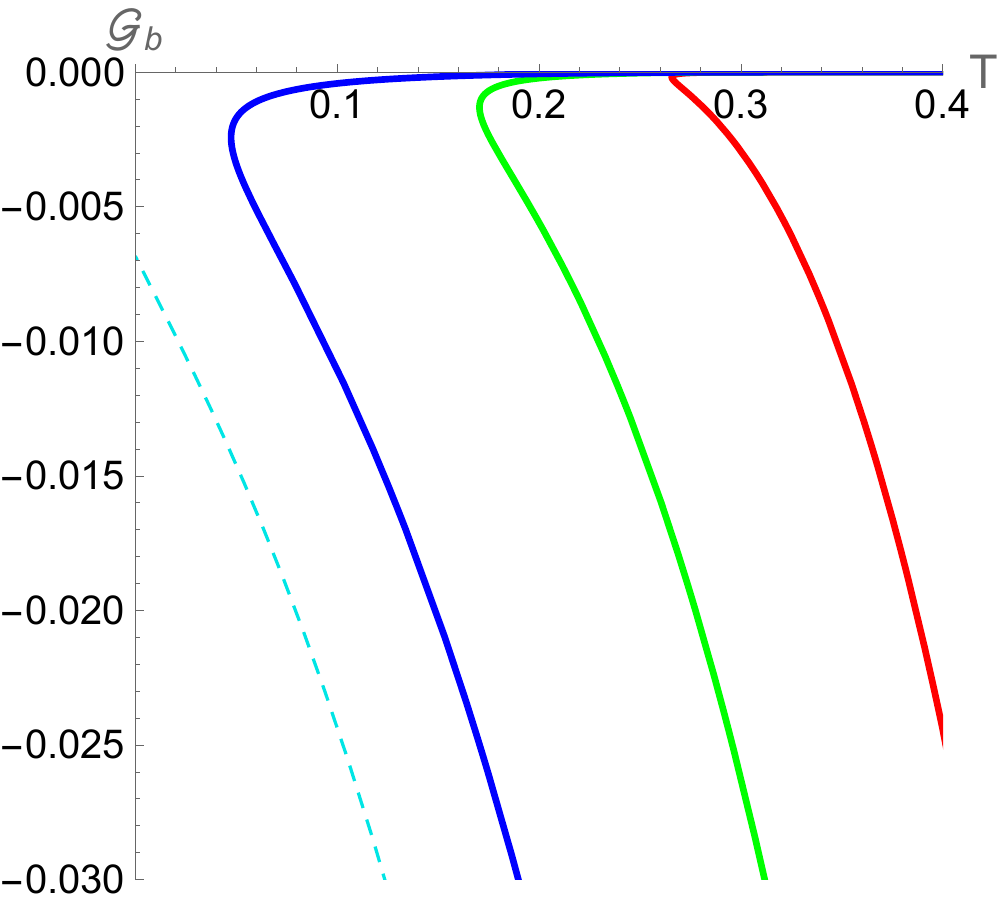}
\caption{\small Gibbs free energy $\mathcal{G}_b$ of the charged hairy black hole as a function of temperature $T$ for various values of chemical potential $\mu$. Here $G_5=1$ and $V_2=1$ are used. Red, green, blue, and cyan curves correspond to $\mu = 0$, $1.3$,  $1.9$, and $2.15$, respectively.}
\label{blackholefreeenergyVtempbotoomup}
\end{minipage}
\end{figure}

The thermodynamic behavior of the black hole is demonstrated in Figs.~\ref{tempVhorizonradiusbottomup} and \ref{blackholefreeenergyVtempbotoomup}. As in the 1RCBH model, two distinct black hole branches emerge in the $(T,z_h)$ plane. The large black hole branch, corresponding to smaller $z_h$ and a negative slope, has positive specific heat and is therefore thermodynamically stable. In contrast, the small black hole branch, characterized by larger $z_h$ and a positive slope, possesses negative specific heat and is thermodynamically unstable. Interestingly, unlike the 1RCBH model, in which two branches emerge only at nonzero chemical potential, the present model exhibits this two-branch structure even in the absence of a chemical potential. Furthermore, for certain finite values of $\mu$, the solution exhibits only a single branch, which terminates at a finite value of $z_h$ where the black hole becomes extremal. This behavior is illustrated by the cyan-dashed curve in Fig.~\ref{tempVhorizonradiusbottomup}.

Fig.~\ref{blackholefreeenergyVtempbotoomup} demonstrates the Gibbs free energy $\mathcal{G}_b$ of the charged hairy black hole as a function of Hawking temperature $T$. We observe that the Gibbs free energy of the large black hole branch is always smaller than that of the unstable small black hole branch. Therefore, the large black hole branch is thermodynamically favored over the small branch at all temperatures. In the subsequent section, we will consider only the thermodynamically favored small $z_h$ phase to study the phase structure between the black hole and soliton solutions. Note that restricting to this stable branch puts an upper bound on the allowed value of $z_h$, which moreover decreases with $\mu$.

\subsection{Charged hairy AdS soliton and its thermodynamics}
\label{hairyadssoliton}
Now we discuss the charged hairy AdS soliton solution of the bottom-up EMS model. Interestingly, here as well, the five-dimensional AdS soliton can be obtained by a double analytic continuation, $(t_b \to ix_s,~ x_b \to it_s)$, along with the analytic continuation of the black hole charge, $(q_b\to-iq_s)$, of the charged hairy black hole metric~(\ref{chargedbhmetric}). The metric for the charged hairy AdS soliton can be expressed as 
\begin{eqnarray}
& & ds_s^2 = \frac{ e^{2A_s(z)}}{z^2} \left[ -dt_s^2 + \frac{dz^2}{g_s(z)} + g_s(z) dx_s^2 + \sum_{i=2}^{3} dx_i^2\right]\nonumber, \\
& & \mathcal{A}_M = \mathcal{A}_t dt_s + \mathcal{A}_s(z) d x_s, \quad \phi = \phi(z),
\label{chargedsolitonmetric}
\end{eqnarray}
where the spatial coordinate $x_s$ is compact with an arbitrary period $L_s$. Here, only the spatial component of the gauge field $\mathcal{A}_s$ has radial dependence, whereas the temporal component $\mathcal{A}_t$ is an arbitrary constant. Explicitly, one gets the following solution for the  AdS soliton
\begin{eqnarray}
&& A_s(z) = -a z^2\,,~~~f(z) = e^{-c z^2 - A_s(z)}\,,~~ \mathcal{A}_s(z) = q_s \left(\frac{e^{c  z_0^2}-e^{c z^2}}{2 c}\right),\nonumber\\
& & \phi(z) = \frac{\sqrt{3}}{2}  \Bigg[2 z \sqrt{a (3 + 2 a z^2)} + 3 \sqrt{2} \tanh^{-1}\left(  \sqrt{\frac{2a z^2}{3 + 2 a z^2}}\right)\Bigg],\nonumber\\
& & g_s(z) = 1 - \frac{C_s \left( 1 + e^{3az^2}(-1 + 3az^2) \right)}{18a^2}\nonumber\\
& & - \frac{q_s^2}{36c} \left[\frac{9 \left( 1 + e^{(3a+c)z^2}\big(-1 + (3a+c)z^2\big) \right)}{(3a+c)^2} -\frac{1 + e^{3az^2}(-1 + 3az^2)}{a^2}  \right],
\label{solitonsolutionsbottomup}
\end{eqnarray}
where $C_s$ is given by
\begin{eqnarray}
& & C_s= \frac{18a^2}{1 + e^{3az_0^2}(-1 + 3az_0^2)}\nonumber\\
& & \times
\left[ 1 - \frac{q_s^2}{36c} \left( \frac{9 \left( 1 + e^{(3a+c)z_0^2}\big(-1 + (3a+c)z_0^2\big) \right)}{(3a+c)^2}  -\frac{1 + e^{3az_0^2}(-1 + 3az_0^2)}{a^2}\right) \right].
\label{Csexpression}
\end{eqnarray}
The magnetic flux $\mathcal{B}$ of the charged hairy soliton is
\begin{eqnarray}
& & \mathcal{B} = \frac{q_s( e^{c z_0^2}-1)}{2c}.
\label{magneticfluxsolitonbottomup}
\end{eqnarray}
In this solution, the spacetime is smoothly capped off at $z = z_0$ with the function $g_s(z)$ vanishing at $z_0$. The radial coordinate runs over the interval $ 0 \le z \le z_0$. In order to avoid a potential conical singularity that may appear at the origin of the soliton, the spatial periodicity $L_s$ of the $x_s$ coordinate is fixed to
\begin{eqnarray}
& & L_s = \frac{4\pi \, e^{-3az_0^2} \left(e^{c z_0^2} - 1\right)}{\left[ 2\mathcal{B}^2 c + C_s \left(e^{c z_0^2} - 1\right) \right] z_0^3}.
\label{periodicitychargedsoliton}
\end{eqnarray}
Since the black hole and soliton solutions share the same asymptotic behavior and UV divergence structure, we employ the same counterterms (\ref{countertermbottomup}) to renormalize the soliton action. The resulting Gibbs free energy of the AdS soliton is given by
\begin{eqnarray}
& & \mathcal{G}_s = -\frac{C_s L_s V_2}{64 \pi G_5}.
\label{solitonfreeenergyBottomup}
\end{eqnarray}
Similarly, from (\ref{stresstensorbh}), the energy of the AdS soliton is found to be
\begin{eqnarray}    
& & M_s =
-\frac{C_s L_s V_2}{64 \pi G_5}.
\label{solitonmassbottomup}
\end{eqnarray}
This expression is again in agreement with Eq.~(\ref{solitonfreeenergyBottomup}), i.e., $\mathcal{G}_s=M_s$, providing a further consistency check of the analytic results.

\begin{figure}[htbp]
\centering
\begin{subfigure}[t]{0.32\linewidth}
\centering
\includegraphics[width=\linewidth]{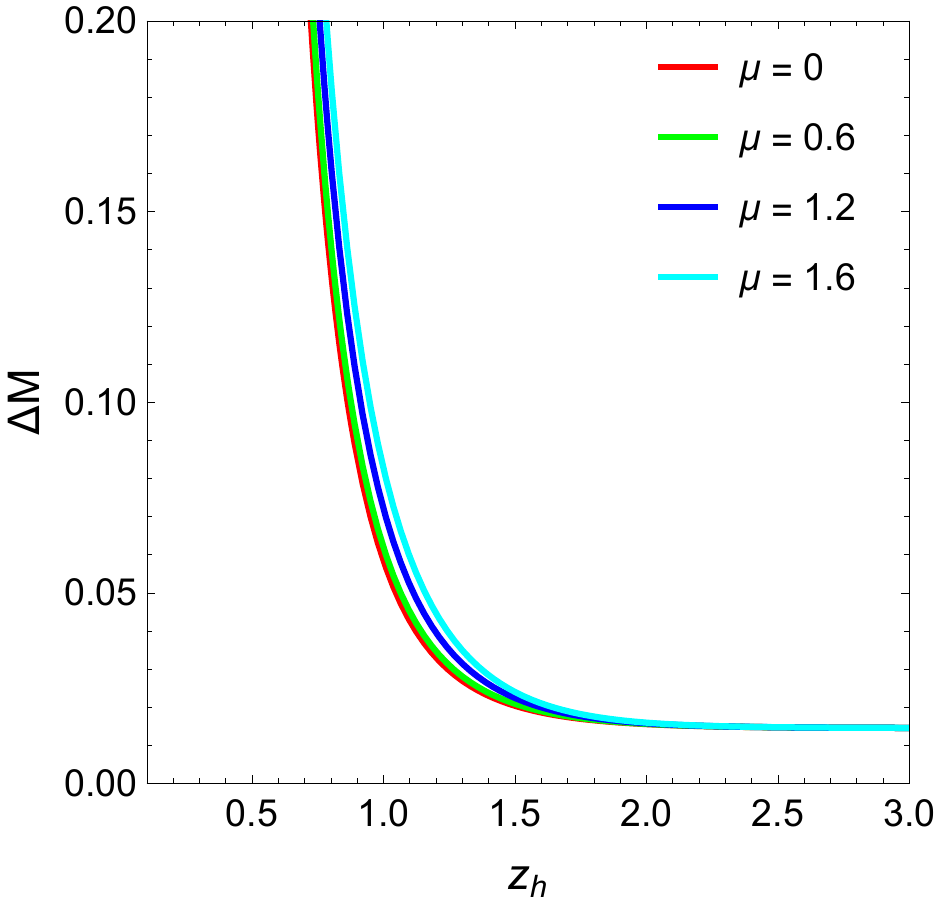}
\caption{}\label{delMvsYforsmallb}
\end{subfigure}
\hfill
\begin{subfigure}[t]{0.32\linewidth}
\centering
\includegraphics[width=\linewidth]{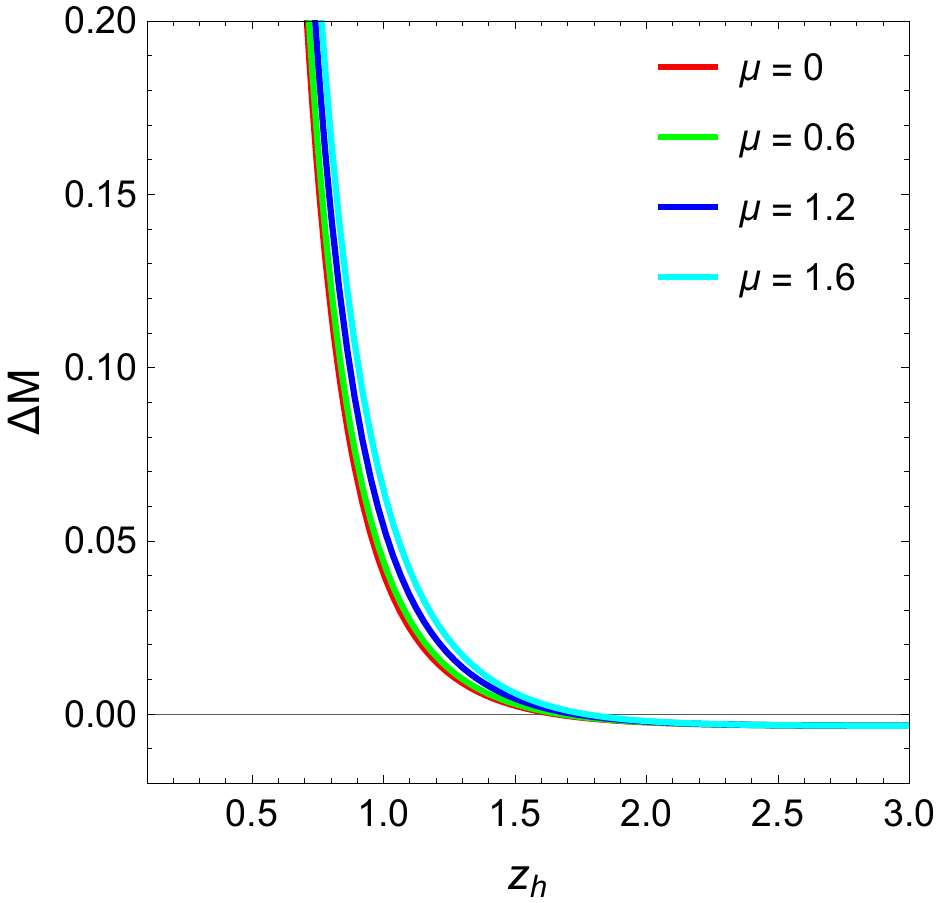}
\caption{}\label{delMvsYforlargeb1}
\end{subfigure}
\hfill
\begin{subfigure}[t]{0.32\linewidth}
\centering
\includegraphics[width=\linewidth]{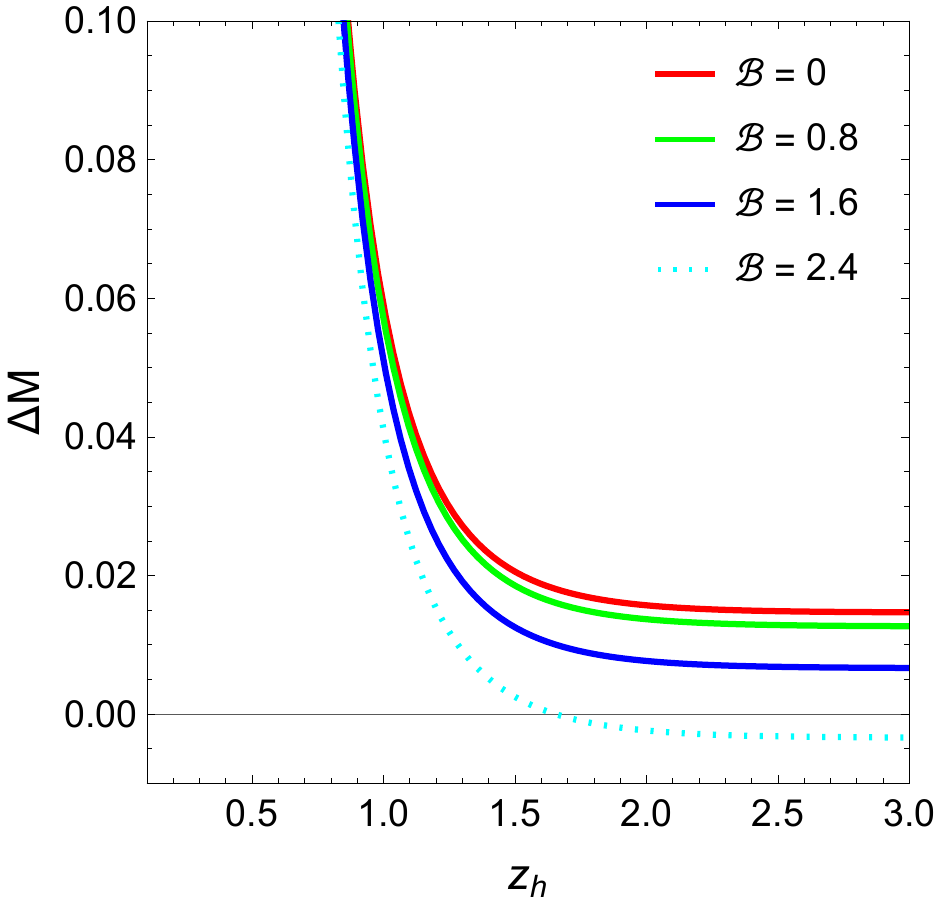}
\caption{}\label{delMvsYforlargeb2}
\end{subfigure}
\caption{\small Mass difference $\Delta M$ as a function of $z_h$ for different values of the chemical potentials for
\protect\hyperlink{fig:delM-a}{(a)} small value of magnetic flux $\mathcal{B} = 0.2$, and for
\protect\hyperlink{fig:delM-b}{(b)} large value of magnetic flux $\mathcal{B} = 2.4$. In panel
\protect\hyperlink{fig:delM-c}{(c)}, the mass difference is shown for different values of the magnetic flux with fixed $\mu = 0.2$.
Here $G_5 = 1$, $V_2 = 1$, and $z_0 = 1$ are used.}
\label{delMvsY}
\end{figure}

We now analyze the mass difference between the charged black hole and soliton.
The mass difference is shown for different values of the chemical potential $\mu$ and magnetic flux $\mathcal{B}$ in Fig.~\ref{delMvsY}. We observe that the energy difference between the charged black hole and the charged soliton is positive for a smaller value of magnetic flux, thereby satisfying the Horowitz-Myers conjecture, as shown in Fig.~\ref{delMvsYforsmallb}. In contrast, the conjecture does not hold for a larger value of magnetic flux, as illustrated in Fig.~\ref{delMvsYforlargeb1}. Essentially, for fixed $\mu$, increasing $\mathcal{B}$ can result in a violation of the conjecture (Fig.~\ref{delMvsYforlargeb2}). In the following, we will consider only those values of the magnetic flux for which the conjecture holds.


\begin{figure}[htbp]
\centering
\begin{minipage}[t]{0.48\linewidth}
\centering
\includegraphics[width=\linewidth]{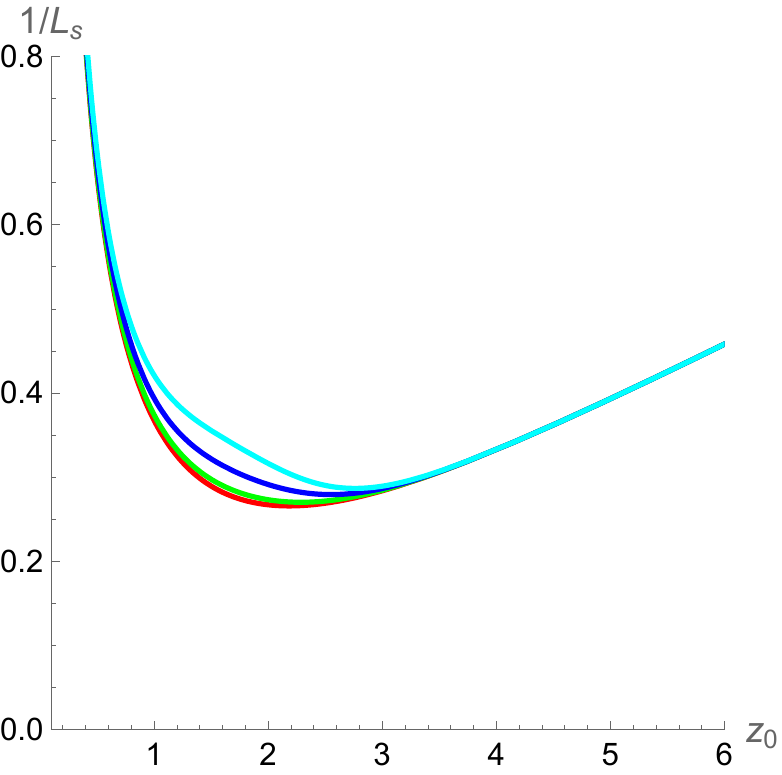}
 \caption{\small Inverse spatial periodicity $1/L_s$ as a function of $z_0$ for various values of magnetic flux $\mathcal{B}$. Red, green, blue, and cyan curves correspond to $\mathcal{B} = 0$, $0.35$, $0.70$, and $1.0$, respectively. }
\label{periodicityVsz0bottomup}
\end{minipage}
\hfill
\begin{minipage}[t]{0.48\linewidth}
\centering
\includegraphics[width=\linewidth]{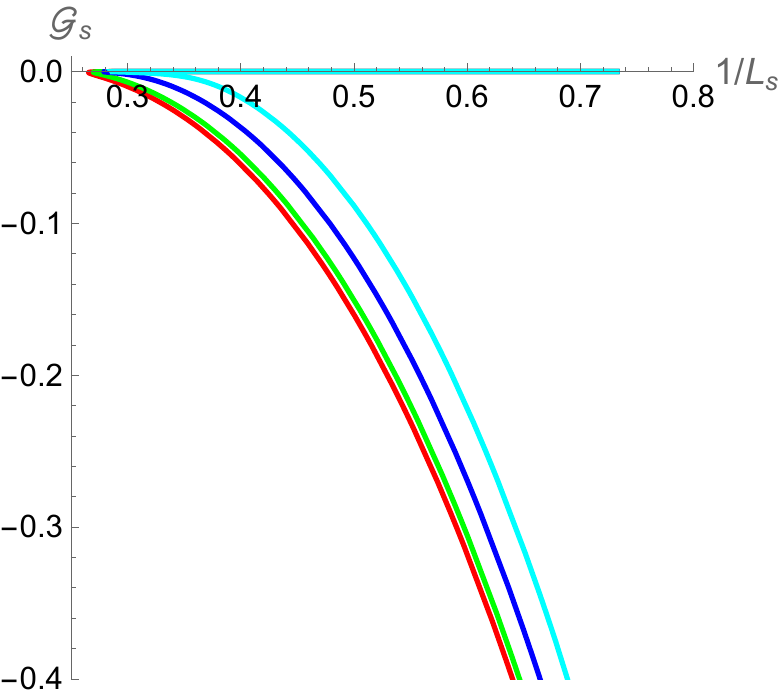}
\caption{\small Gibbs Free energy $\mathcal{G}_s$ of the charged hairy AdS soliton as a function of inverse spatial periodicity  $1/L_s$ for various values of magnetic flux $\mathcal{B}$. Here $G_5=1$ and $V_2=1$ are used. Red, green, blue, and cyan curves correspond to $\mathcal{B} = 0$, $0.35$, $0.70$, and $1.0$, respectively.}
\label{freeenergyvsperiodictybottomup}
\end{minipage}
\end{figure}

The thermodynamic phase structure of the soliton phase is shown in Figs.~\ref{periodicityVsz0bottomup} and \ref{freeenergyvsperiodictybottomup}. Interestingly, analogous to the black hole case, there are two soliton branches for a given value of $L_s$. The branch at smaller $z_0$ consistently has a lower free energy than the branch at larger $z_0$, making the small-$z_0$ branch thermodynamically preferred. This is shown in Fig.~\ref{freeenergyvsperiodictybottomup}. In the following analysis of the black hole-soliton phase structure, we therefore retain only the favored small-$z_0$ soliton branch. Restricting to this branch imposes an upper bound on the allowed values of $z_0$ for a fixed $\mathcal{B}$. Notably, this maximum value of $z_0$ increases with $\mathcal{B}$. This is quite distinct from the black hole case, wherein the maximum allowed value of $ z_h$ shrinks as $\mu$ increases.

\subsection{Phase transition between charged hairy black hole and soliton}
We now investigate the competition between the black hole and
soliton phases. The Gibbs free energy difference between the black hole and soliton phases is given by 
\begin{equation}
 \Delta \mathcal{G} = \mathcal{G}_b - \mathcal{G}_s = \frac{L_b V_2}{64\pi G_5}\left(C_s - C_b \right)\,,
    \label{eq:Gibbsdiffbottomup}
\end{equation}
where $C_b$ and $C_s$ are given in Eqs.~(\ref{Cbexpression}) and (\ref{Csexpression}), respectively. At this point, it is useful to introduce the following functions
\begin{eqnarray}
& & \mathcal{H}(z)=1+e^{3az^2}(3az^2-1)\,,~~ \mathcal{D}(z)=1+e^{(3a+c)z^2}
\left[(3a+c)z^2-1\right]\,, \\ \nonumber 
& & \alpha(z)=\frac{18a^2}{\mathcal{H}(z)}\,,~~~\kappa(z)=
-\frac{c}{9\left(e^{cz^2}-1\right)^2}
\left[
\frac{\mathcal{H}(z)}{a^2}
-\frac{9\mathcal{D}(z)}{(3a+c)^2}
\right],
\end{eqnarray}
in terms of which $C_b$ and $C_s$ reduce to
\begin{equation}
    C_b=\alpha(z_h)\left[1+\kappa(z_h)\mu^2\right],
    \qquad
    C_s=\alpha(z_0)\left[1-\kappa(z_0)\mathcal{B}^2\right].
    \label{eq:CbCscompact}
\end{equation}
Note that $\kappa(z)$ is positive. Therefore, increasing $\mu$ increases
$C_b$, whereas increasing $\mathcal{B}$ decreases $C_s$. This makes the effect of the chemical potential and magnetic
field particularly transparent. In particular, increasing $\mu$ and $\mathcal{B}$ favors the black hole phase.

To proceed further, it is convenient to define the following dimensionless parameters
\begin{equation}
    \xi=az_h^2\,,\qquad
    \chi=cz_h^2\,,\qquad
    y=\frac{z_0^2}{z_h^2},
    \qquad
    u=\mu z_h\,,\qquad
    b=\mathcal{B}z_0,
    \label{eq:dimensionlessvariables}
\end{equation}
and introduce the dimensionless function
\begin{equation}
K(\xi,\chi)=
-\frac{\chi}{9(e^\chi-1)^2}
\left[
\frac{\mathcal{H}(\xi)}{\xi^2}
-\frac{9\mathcal{D}(\xi,\chi)}{(3\xi+\chi)^2}
\right].
\label{eq:Kdimensionless}
\end{equation}
The relation between this function and $\kappa(z)$ is
$K(az^2,cz^2)=\kappa(z)/z^2$. For convenience, we further define\footnote{Here $\mathcal{R}$ should not be confused with the Ricci scalar of the boundary metric.}
\begin{equation}
    K_h=K(\xi,\chi),\qquad
    K_0=K(\xi y,\chi y),\qquad
    \mathcal{R}=\frac{\mathcal{H}(\xi y)}{\mathcal{H}(\xi)}.
    \label{eq:KhK0R}
\end{equation}
Consequently, Eq.~\eqref{eq:CbCscompact} becomes
\begin{equation}
    C_b=\alpha(z_h)(1+K_h u^2),
    \qquad
    C_s=\alpha(z_0)(1-K_0 b^2).
    \label{eq:CbCsdimensionless}
\end{equation}
Using the fact that \(\alpha(z_h)/\alpha(z_0)=\mathcal{R}\), the Gibbs free energy difference takes the following form
\begin{equation}
\Delta\mathcal{G} = \frac{L_bV_2\alpha(z_0)}{64\pi G_5}
\left[
1-\mathcal{R}-K_0 b^2-\mathcal{R} K_h u^2
\right].
\label{eq:DeltaGreduced}
\end{equation}
Since the prefactor in this expression is positive, the phase
structure is completely determined by the dimensionless quantity
\begin{equation}
\Delta_{\rm red} =1 - \mathcal{R} - K_0 b^2 - \mathcal{R} K_h u^2.
    \label{eq:Deltareduced}
\end{equation}
In particular, the soliton phase is thermodynamically preferred
when \(\Delta_{\rm red}>0\), while the black hole phase is preferred
when \(\Delta_{\rm red}<0\). The two phases coexist along the curve
\begin{equation}
K_0 b^2 + \mathcal{R} K_h u^2 = 1- \mathcal{R}.
    \label{eq:phaseboundary}
\end{equation}
For $z_0<z_h$, one has $0<\mathcal{R}<1$. Since $K_0$ and $K_h$
are positive, Eq.~\eqref{eq:phaseboundary} describes an ellipse
in the $(u,b)$ plane. Its intercepts with the two coordinate axes
are
\begin{equation}
    u_c=\sqrt{\frac{1-\mathcal{R}}{\mathcal{R} K_h}},
    \qquad
    b_c=\sqrt{\frac{1-\mathcal{R}}{K_0}}.
    \label{eq:ellipseintercepts}
\end{equation}
The region enclosed by this ellipse corresponds to the
thermodynamically preferred soliton phase, whereas the region
outside it is dominated by the black hole phase. Thus, as is observed earlier, at fixed
values of $z_h$ and $z_0$, increasing either the chemical
potential or the magnetic field eventually drives the system
from the soliton phase to the black hole phase.

\begin{figure}[htbp]
\centering
\begin{minipage}[t]{0.48\linewidth}
\centering
\includegraphics[width=0.95\linewidth,height=0.85\textwidth]{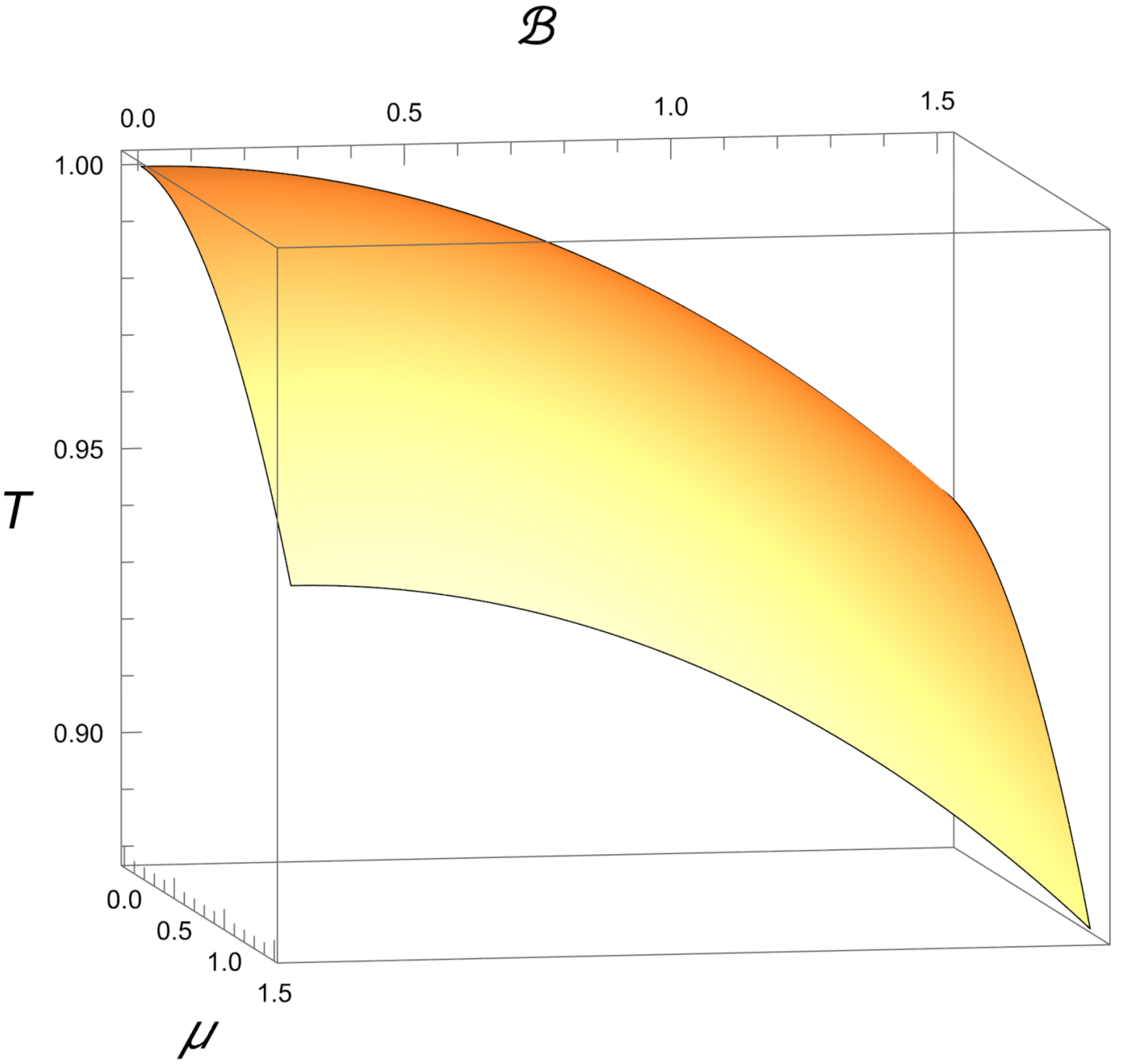}
 \caption{\small Coexistence surface in the three-dimensional parameter space $(T,~\mu,~\mathcal{B}$). Here $L_s = 1$ is considered. }
\label{3DphasediagramLb1bottomup}
\end{minipage}
\hfill
\begin{minipage}[t]{0.48\linewidth}
\centering
\includegraphics[width=0.95\linewidth,height=0.85\textwidth]{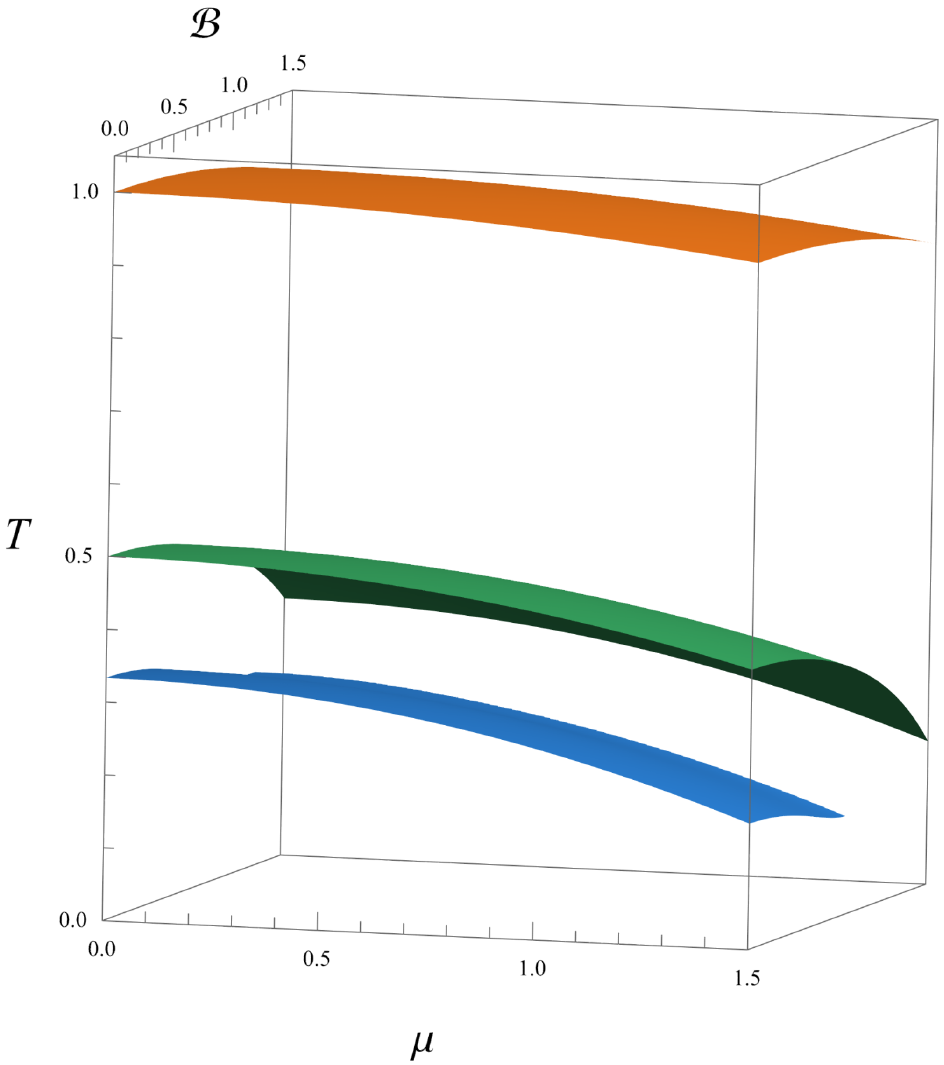}
\caption{\small Coexistence surfaces in the three-dimensional parameter space $(T,~\mu,~\mathcal{B}$). Here red, green, and blue surfaces correspond to $L_s = 1$, $2$, and $3$ respectively. }
\label{3DphasediagramvsLbbottomup}
\end{minipage}
\end{figure}


We now investigate the thermodynamic phase structure in the three-dimensional parameter space $(T,\mu,\mathcal{B})$ for different values of the compactification length $L_b=L_s$. In performing this analysis, we consider only the thermodynamically favored black hole and soliton branches. Accordingly, for each value of $\mu$ and $\mathcal{B}$, the radial parameters $z_h$ and $z_0$ are restricted to their respective physically allowed ranges, namely, $0<z_h<z_h^{\max}(\mu)$ and $0<z_0<z_0^{\max}(\mathcal{B})$. The resulting two-dimensional coexistence surfaces embedded in the three-dimensional $(T,\mu,\mathcal{B})$ parameter space are displayed in Figs.~\ref{3DphasediagramLb1bottomup} and \ref{3DphasediagramvsLbbottomup}. Each point on these surfaces corresponds to a configuration for which the Gibbs free energies of the black hole and soliton phases coincide. The coexistence surface therefore separates the regions of parameter space in which the black hole and soliton configurations are thermodynamically favored. In particular, wherever both solutions exist, the region above (below) the coexistence surface corresponds to the black hole (soliton) dominated phase.

Several interesting features can be observed from these figures. First, for a fixed value of $L_s$, the critical temperature decreases with increasing chemical potential and magnetic flux, indicating that both $\mu$ and $\mathcal{B}$ favor the black hole phase over the soliton phase. In the absence of chemical potential and magnetic flux, the critical temperature reduces to $T_c=1/L_s$, as expected from the symmetry between the Euclidean temporal and compact spatial directions of the neutral black hole and soliton geometries. Second, the compactification length plays an important role in determining the shape and extent of the coexistence surface. Increasing $L_s$ not only lowers the critical temperature but also enhances its sensitivity to variations in $\mu$ and $\mathcal{B}$. For smaller values of $L_s$, the coexistence surface exhibits a relatively mild variation with these parameters, whereas for larger values of $L_s$, the surface becomes considerably steeper. This suggests that the thermodynamic competition between the black hole and soliton phases becomes increasingly sensitive to the chemical potential and magnetic flux as the size of the compact spatial direction increases.

Another interesting observation concerns the dependence of the extent of the coexistence surfaces in the $(\mu,\mathcal{B})$ plane on the compactification length $L_s$. For sufficiently small values of $L_s$, the coexistence surfaces extend throughout the considered parameter range. However, as $L_s$ increases, the coexistence surfaces may terminate within this range. Such a termination is a consequence of the physical restrictions on the thermodynamically favored black hole and soliton branches. In particular, beyond certain combinations of $\mu$ and $\mathcal{B}$, the equality of the Gibbs free energies can no longer be realized within the physically admissible domains of both configurations.

Overall, our analysis reveals a nontrivial interplay between the chemical potential, magnetic flux, and compactification length in governing the thermodynamic competition between the black hole and soliton phases in this bottom-up model. In particular, increasing any of these three parameters tends to suppress the critical temperature, thereby reducing the region of parameter space in which the soliton phase is thermodynamically favored.

\section{Conclusion}
\label{conclusion}
In this work, we carried out a detailed investigation of the nature of the phase transition structure between planar charged black holes and corresponding solitons in five-dimensional EMS gravity in the grand canonical ensemble. Our analysis focused on three distinct yet physically motivated models that span both top-down and bottom-up approaches within the holographic framework. We investigated the two top-down holographic models: 1R- and 2R-charged models, which are derived from consistent truncations of the maximally supersymmetric gauged supergravity in five dimensions. In addition, we also carried out the thermodynamics of an analytic bottom-up holographic QCD model based on the potential-reconstruction method. By comparing the Gibbs free energies of the black hole and soliton configurations, with appropriately matched boundary conditions, we have explored their thermodynamic competition as a function of temperature, chemical potential, magnetic flux, and spatial compactification length.

Among the top-down models, we observed that the 1R-charged model possesses two branches of black hole solutions with a critical point in its phase diagram. We then investigate the thermodynamics of the 1R-charged black hole and soliton solutions by computing the Gibbs free energy and mass using the holographic renormalization procedure, and find that they satisfy the differential first law and other thermodynamic relations. Furthermore, there occurs a phase transition between the 1R-charged black hole and soliton phases. Here, the coexistence condition reduces to a cubic equation in the dimensionless horizon parameter. Increasing the dimensionless chemical potential or magnetic flux reduces the soliton-favored region, eventually leading to the disappearance of thermodynamic coexistence. Interestingly, increasing the spatial compactification length shifts the coexistence surfaces towards smaller values of the magnetic flux and extends the range of chemical potential over which phase coexistence is possible. 
In contrast, the 2R-charged model possesses only a single black hole branch and exhibits a considerably simpler phase structure, characterized by circular phase boundaries in the dimensionless parameter space and ellipsoidal coexistence surfaces in the thermodynamic parameter space. Increasing either the chemical potential or magnetic flux lowers the coexistence temperature, with both parameters entering the coexistence condition symmetrically. Essentially, increasing $\mu$ and $\mathcal{B}$ reduces the extent of the soliton favored space. Unlike in the 1R-charged model, increasing the spatial compactification length reduces the extent of the soliton-favored region. 

The bottom-up EMS model exhibits a comparatively richer phase structure owing to the existence of multiple branches of both black hole and soliton configurations. Restricting our analysis to their thermodynamically preferred branches, we find a nontrivial dependence of the coexistence surfaces on the chemical potential, magnetic flux, and spatial compactification length. In particular, the physical restrictions on the horizon and soliton tip coordinates limit the extent of the coexistence surfaces, leading to their termination within the thermodynamic parameter space for sufficiently large spatial compactification lengths. Our numerical results show that the coexistence temperature decreases as the chemical potential and magnetic flux increase, with a stronger dependence at larger spatial compactification lengths. Overall, our results demonstrate that the thermodynamic competition between planar black holes and solitons is a robust feature of EMS gravity, although the location, extent, and termination of the coexistence surfaces are strongly model dependent. In all three models, the soliton phase is generally favored at lower temperatures, whereas the black hole phase dominates at higher temperatures.

 There are several interesting directions in which the present work can be extended. It would be worthwhile to investigate how the distinct thermodynamic phase structures identified here manifest themselves in other physical observables, such as the Wilson loop, entanglement entropy, holographic complexity, and transport coefficients. In particular, examining the behavior of these observables near the coexistence and termination boundaries may provide further insights into the nature of the underlying confinement/deconfinement-like transitions. Another interesting direction would be to extend the present analysis to anisotropic gravitational backgrounds, such as those with an external magnetic field, which would provide a complementary perspective on the interplay between finite density, magnetic effects, spatial compactification, and confinement. We hope to address some of these issues in future investigations.

\bibliography{References}

\begin{thebibliography}{10}

\bibitem{Maldacena:1997re}
Juan~Martin Maldacena.
\newblock {The Large $N$ limit of superconformal field theories and
  supergravity}.
\newblock {\em Adv. Theor. Math. Phys.}, 2:231--252, 1998.

\bibitem{Gubser:1998bc}
S.~S. Gubser, Igor~R. Klebanov, and Alexander~M. Polyakov.
\newblock {Gauge theory correlators from noncritical string theory}.
\newblock {\em Phys. Lett. B}, 428:105--114, 1998.

\bibitem{Witten:1998qj}
Edward Witten.
\newblock {Anti de Sitter space and holography}.
\newblock {\em Adv. Theor. Math. Phys.}, 2:253--291, 1998.

\bibitem{Hawking:1982dh}
S.~W. Hawking and Don~N. Page.
\newblock {Thermodynamics of Black Holes in anti-De Sitter Space}.
\newblock {\em Commun. Math. Phys.}, 87:577, 1983.

\bibitem{Witten:1998zw}
Edward Witten.
\newblock {Anti-de Sitter space, thermal phase transition, and confinement in
  gauge theories}.
\newblock {\em Adv. Theor. Math. Phys.}, 2:505--532, 1998.

\bibitem{Chamblin:1999tk}
Andrew Chamblin, Roberto Emparan, Clifford~V. Johnson, and Robert~C. Myers.
\newblock {Charged AdS black holes and catastrophic holography}.
\newblock {\em Phys. Rev. D}, 60:064018, 1999.

\bibitem{Chamblin:1999hg}
Andrew Chamblin, Roberto Emparan, Clifford~V. Johnson, and Robert~C. Myers.
\newblock {Holography, thermodynamics and fluctuations of charged AdS black
  holes}.
\newblock {\em Phys. Rev. D}, 60:104026, 1999.

\bibitem{Cvetic:1999ne}
Mirjam Cvetic and Steven~S. Gubser.
\newblock {Phases of R charged black holes, spinning branes and strongly
  coupled gauge theories}.
\newblock {\em JHEP}, 04:024, 1999.

\bibitem{Kubiznak:2012wp}
David Kubiznak and Robert~B. Mann.
\newblock {P-V criticality of charged AdS black holes}.
\newblock {\em JHEP}, 07:033, 2012.

\bibitem{Caldarelli:1999xj}
Marco~M. Caldarelli, Guido Cognola, and Dietmar Klemm.
\newblock {Thermodynamics of Kerr-Newman-AdS black holes and conformal field
  theories}.
\newblock {\em Class. Quant. Grav.}, 17:399--420, 2000.

\bibitem{Mahapatra:2016dae}
Subhash Mahapatra.
\newblock {Thermodynamics, Phase Transition and Quasinormal modes with Weyl
  corrections}.
\newblock {\em JHEP}, 04:142, 2016.

\bibitem{Sahay:2010tx}
Anurag Sahay, Tapobrata Sarkar, and Gautam Sengupta.
\newblock {On the Thermodynamic Geometry and Critical Phenomena of AdS Black
  Holes}.
\newblock {\em JHEP}, 07:082, 2010.

\bibitem{Sahay:2010wi}
Anurag Sahay, Tapobrata Sarkar, and Gautam Sengupta.
\newblock {Thermodynamic Geometry and Phase Transitions in Kerr-Newman-AdS
  Black Holes}.
\newblock {\em JHEP}, 04:118, 2010.

\bibitem{Kubiznak:2016qmn}
David Kubiznak, Robert~B. Mann, and Mae Teo.
\newblock {Black hole chemistry: thermodynamics with Lambda}.
\newblock {\em Class. Quant. Grav.}, 34(6):063001, 2017.

\bibitem{Horowitz:1998ha}
Gary~T. Horowitz and Robert~C. Myers.
\newblock {The AdS / CFT correspondence and a new positive energy conjecture
  for general relativity}.
\newblock {\em Phys. Rev. D}, 59:026005, 1998.

\bibitem{Surya:2001vj}
Sumati Surya, Kristin Schleich, and Donald~M. Witt.
\newblock {Phase transitions for flat AdS black holes}.
\newblock {\em Phys. Rev. Lett.}, 86:5231--5234, 2001.

\bibitem{Galloway:2001uv}
G.~J. Galloway, S.~Surya, and E.~Woolgar.
\newblock {A Uniqueness theorem for the AdS soliton}.
\newblock {\em Phys. Rev. Lett.}, 88:101102, 2002.

\bibitem{Galloway:2002ai}
G.~J. Galloway, S.~Surya, and E.~Woolgar.
\newblock {On the geometry and mass of static, asymptotically AdS space-times,
  and the uniqueness of the AdS soliton}.
\newblock {\em Commun. Math. Phys.}, 241:1--25, 2003.

\bibitem{Woolgar:2016axs}
Eric Woolgar.
\newblock {The rigid Horowitz-Myers conjecture}.
\newblock {\em JHEP}, 03:104, 2017.

\bibitem{Anabalon:2021tua}
Andres Anabalon and Simon~F. Ross.
\newblock {Supersymmetric solitons and a degeneracy of solutions in AdS/CFT}.
\newblock {\em JHEP}, 07:015, 2021.

\bibitem{Chatzis:2024kdu}
Dimitrios Chatzis, Ali Fatemiabhari, Carlos Nunez, and Peter Weck.
\newblock {SCFT deformations via uplifted solitons}.
\newblock {\em Nucl. Phys. B}, 1006:116659, 2024.

\bibitem{Nishioka:2006gr}
Tatsuma Nishioka and Tadashi Takayanagi.
\newblock {AdS Bubbles, Entropy and Closed String Tachyons}.
\newblock {\em JHEP}, 01:090, 2007.

\bibitem{Nishioka:2009zj}
Tatsuma Nishioka, Shinsei Ryu, and Tadashi Takayanagi.
\newblock {Holographic Superconductor/Insulator Transition at Zero
  Temperature}.
\newblock {\em JHEP}, 03:131, 2010.

\bibitem{Klebanov:2007ws}
Igor~R. Klebanov, David Kutasov, and Arvind Murugan.
\newblock {Entanglement as a probe of confinement}.
\newblock {\em Nucl. Phys. B}, 796:274--293, 2008.

\bibitem{Jain:2020rbb}
Parul Jain and Subhash Mahapatra.
\newblock {Mixed state entanglement measures as probe for confinement}.
\newblock {\em Phys. Rev. D}, 102:126022, 2020.

\bibitem{Shukla:2024wsu}
Bhaskar Shukla, Owais Riyaz, and Subhash Mahapatra.
\newblock {Classical and quantum chaos of closed strings on a charged confining
  holographic background}.
\newblock {\em Phys. Rev. D}, 111(6):066019, 2025.

\bibitem{Nongmaithem:2026rop}
Jasper Nongmaithem, Deepak~Kumar Kar, Ayush Kumar, Shreeya~Rajesh Parab, David
  Dudal, and Subhash Mahapatra.
\newblock {Holographic Krylov complexity in confining backgrounds: particle,
  string, and frames}.
\newblock 10 2026.

\bibitem{Cai:2007wz}
Rong-Gen Cai, Sang~Pyo Kim, and Bin Wang.
\newblock {Ricci flat black holes and Hawking-Page phase transition in
  Gauss-Bonnet gravity and dilaton gravity}.
\newblock {\em Phys. Rev. D}, 76:024011, 2007.

\bibitem{Sajadi:2026xpo}
Seyed~Naseh Sajadi, Robert~B. Mann, and Petarpa Boonserm.
\newblock {Charged Soliton/Black Hole Phase Transitions in Higher-Order
  Lovelock Gravities}.
\newblock 11 2026.

\bibitem{Anabalon:2019tcy}
Andres Anabalon, Dumitru Astefanesei, David Choque, and Jose~D. Edelstein.
\newblock {Phase transitions of neutral planar hairy AdS black holes}.
\newblock {\em JHEP}, 07:129, 2020.

\bibitem{Anabalon:2016izw}
Andres Anabalon, Dumitru Astefanesei, and David Choque.
\newblock {Hairy AdS Solitons}.
\newblock {\em Phys. Lett. B}, 762:80--85, 2016.

\bibitem{Mohanty:2026hfg}
Som~Abhisek Mohanty and Subhash Mahapatra.
\newblock {Phase transitions in primary hair planar black holes and solitons}.
\newblock {\em Nucl. Phys. B}, 1033:117717, 2026.

\bibitem{Banerjee:2026dpt}
Aritra Banerjee, Adrita Chakraborty, Sanjay Pant, and Balbeer Singh.
\newblock {Probing hairy black hole-soliton transitions via Krylov Complexity}.
\newblock 12 2026.

\bibitem{Banerjee:2007by}
Nabamita Banerjee and Suvankar Dutta.
\newblock {Phase transition of electrically charged Ricci-flat black holes}.
\newblock {\em JHEP}, 07:047, 2007.

\bibitem{Anabalon:2022ksf}
Andr{\'e}s Anabal{\'o}n, Patrick Concha, Julio Oliva, Constanza Quijada, and
  Evelyn Rodr{\'\i}guez.
\newblock {Phase transitions for charged planar solitons in AdS}.
\newblock {\em Phys. Lett. B}, 835:137521, 2022.

\bibitem{Quijada:2023fkc}
Constanza Quijada, Andr{\'e}s Anabal{\'o}n, Robert~B. Mann, and Julio Oliva.
\newblock {Triple points of gravitational AdS solitons and black holes}.
\newblock {\em Phys. Rev. D}, 110(2):L021902, 2024.

\bibitem{Bravo-Gaete:2026hoe}
Mois{\'e}s Bravo-Gaete, Moaathe~Belhaj Ahmed, Robert~B. Mann, and Constanza
  Quijada.
\newblock {Multicritical points of gravitational solitons and a black hole in
  four dimensions}.
\newblock {\em Phys. Rev. D}, 114(4):044037, 2026.

\bibitem{Gubser:2008ny}
Steven~S. Gubser and Abhinav Nellore.
\newblock {Mimicking the QCD equation of state with a dual black hole}.
\newblock {\em Phys. Rev. D}, 78:086007, 2008.

\bibitem{DeWolfe:2010he}
Oliver DeWolfe, Steven~S. Gubser, and Christopher Rosen.
\newblock {A holographic critical point}.
\newblock {\em Phys. Rev. D}, 83:086005, 2011.

\bibitem{Bohra:2020qom}
Hardik Bohra, David Dudal, Ali Hajilou, and Subhash Mahapatra.
\newblock {Chiral transition in the probe approximation from an
  Einstein-Maxwell-dilaton gravity model}.
\newblock {\em Phys. Rev. D}, 103(8):086021, 2021.

\bibitem{Jena:2022nzw}
Siddhi~Swarupa Jena, Bhaskar Shukla, David Dudal, and Subhash Mahapatra.
\newblock {Entropic force and real-time dynamics of holographic quarkonium in a
  magnetic field}.
\newblock {\em Phys. Rev. D}, 105(8):086011, 2022.

\bibitem{Dudal:2017max}
David Dudal and Subhash Mahapatra.
\newblock {Thermal entropy of a quark-antiquark pair above and below
  deconfinement from a dynamical holographic QCD model}.
\newblock {\em Phys. Rev. D}, 96(12):126010, 2017.

\bibitem{Bohra:2019ebj}
Hardik Bohra, David Dudal, Ali Hajilou, and Subhash Mahapatra.
\newblock {Anisotropic string tensions and inversely magnetic catalyzed
  deconfinement from a dynamical AdS/QCD model}.
\newblock {\em Phys. Lett. B}, 801:135184, 2020.

\bibitem{Astefanesei:2023sep}
Dumitru Astefanesei, Paulina Cabrera, Robert~B. Mann, and Ra{\'u}l Rojas.
\newblock {Extended phase space thermodynamics for hairy black holes}.
\newblock {\em Phys. Rev. D}, 108(10):104047, 2023.

\bibitem{Guo:2021ere}
Guangzhou Guo, Peng Wang, Houwen Wu, and Haitang Yang.
\newblock {Thermodynamics and phase structure of an Einstein-Maxwell-scalar
  model in extended phase space}.
\newblock {\em Phys. Rev. D}, 105(6):064069, 2022.

\bibitem{Giribet:2014fla}
Gaston Giribet, Andres Goya, and Julio Oliva.
\newblock {Different phases of hairy black holes in AdS5 space}.
\newblock {\em Phys. Rev. D}, 91(4):045031, 2015.

\bibitem{Hennigar:2015wxa}
Robie~A. Hennigar and Robert~B. Mann.
\newblock {Reentrant Phase Transitions and van der Waals Behaviour for Hairy
  Black Holes}.
\newblock {\em Entropy}, 17(12):8056--8072, 2015.

\bibitem{Daripa:2024ksg}
Ayan Daripa and Subhash Mahapatra.
\newblock {Analytic three-dimensional primary hair charged black holes with
  Coulomb-like electrodynamics and their thermodynamics}.
\newblock {\em Phys. Rev. D}, 109(12):124039, 2024.

\bibitem{Priyadarshinee:2023cmi}
Supragyan Priyadarshinee and Subhash Mahapatra.
\newblock {Analytic three-dimensional primary hair charged black holes and
  thermodynamics}.
\newblock {\em Phys. Rev. D}, 108(4):044017, 2023.

\bibitem{Behrndt:1998jd}
K.~Behrndt, Mirjam Cvetic, and W.~A. Sabra.
\newblock {Nonextreme black holes of five-dimensional N=2 AdS supergravity}.
\newblock {\em Nucl. Phys. B}, 553:317--332, 1999.

\bibitem{DeWolfe:2011ts}
Oliver DeWolfe, Steven~S. Gubser, and Christopher Rosen.
\newblock {Dynamic critical phenomena at a holographic critical point}.
\newblock {\em Phys. Rev. D}, 84:126014, 2011.

\bibitem{DeWolfe:2012uv}
Oliver DeWolfe, Steven~S. Gubser, and Christopher Rosen.
\newblock {Fermi surfaces in N=4 Super-Yang-Mills theory}.
\newblock {\em Phys. Rev. D}, 86:106002, 2012.

\bibitem{Lilani:2025wnd}
Nikesh Lilani, Dilpreet Sandhu, and Subhash Mahapatra.
\newblock {Comparative study of the butterfly velocity in holographic QCD
  models at finite temperature and chemical potential}.
\newblock {\em Phys. Rev. D}, 112(4):046012, 2025.

\bibitem{Finazzo:2016psx}
Stefano~I. Finazzo, Romulo Rougemont, Maicon Zaniboni, Renato Critelli, and
  Jorge Noronha.
\newblock {Critical behavior of non-hydrodynamic quasinormal modes in a
  strongly coupled plasma}.
\newblock {\em JHEP}, 01:137, 2017.

\bibitem{deOliveira:2024bgh}
Gustavo de~Oliveira and Romulo Rougemont.
\newblock {New purely damped pairs of quasinormal modes in a hot and dense
  strongly-coupled plasma}.
\newblock {\em JHEP}, 11:079, 2024.

\bibitem{deOliveira:2025qwe}
Gustavo de~Oliveira, Ronaldo~F. Costa, Lucas~C. Celeri, and Romulo Rougemont.
\newblock {Mutual information and holographic entanglement entropy for strongly
  coupled R-charged plasmas}.
\newblock {\em Phys. Rev. D}, 112(6):066010, 2025.

\bibitem{Karan:2023hfk}
Debanjan Karan and Sanjay Pant.
\newblock {Entanglement and Chaos near critical point in strongly coupled Gauge
  theory}.
\newblock {\em Eur. Phys. J. C}, 84(2):113, 2024.

\bibitem{Ebrahim:2018uky}
H.~Ebrahim, M.~Asadi, and M.~Ali-Akbari.
\newblock {Evolution of Holographic Complexity Near Critical Point}.
\newblock {\em JHEP}, 09:023, 2019.

\bibitem{Gursoy:2010fj}
Umut Gursoy, Elias Kiritsis, Liuba Mazzanti, Georgios Michalogiorgakis, and
  Francesco Nitti.
\newblock {Improved Holographic QCD}.
\newblock {\em Lect. Notes Phys.}, 828:79--146, 2011.

\bibitem{Karch:2006pv}
Andreas Karch, Emanuel Katz, Dam~T. Son, and Mikhail~A. Stephanov.
\newblock {Linear confinement and AdS/QCD}.
\newblock {\em Phys. Rev. D}, 74:015005, 2006.

\bibitem{Gursoy:2007cb}
U.~Gursoy and E.~Kiritsis.
\newblock {Exploring improved holographic theories for QCD: Part I}.
\newblock {\em JHEP}, 02:032, 2008.

\bibitem{Dudal:2018ztm}
David Dudal and Subhash Mahapatra.
\newblock {Interplay between the holographic QCD phase diagram and entanglement
  entropy}.
\newblock {\em JHEP}, 07:120, 2018.

\bibitem{Mahapatra:2019uql}
Subhash Mahapatra.
\newblock {Interplay between the holographic QCD phase diagram and mutual
  {\textbackslash}{\&} $n$-partite information}.
\newblock {\em JHEP}, 04:137, 2019.

\bibitem{Herzog:2006ra}
Christopher~P. Herzog.
\newblock {A Holographic Prediction of the Deconfinement Temperature}.
\newblock {\em Phys. Rev. Lett.}, 98:091601, 2007.

\bibitem{Knaute:2017opk}
J.~Knaute, R.~Yaresko, and B.~K{\"a}mpfer.
\newblock {Holographic QCD phase diagram with critical point from
  Einstein{\textendash}Maxwell-dilaton dynamics}.
\newblock {\em Phys. Lett. B}, 778:419--425, 2018.

\bibitem{Critelli:2017oub}
Renato Critelli, Jorge Noronha, Jacquelyn Noronha-Hostler, Israel Portillo,
  Claudia Ratti, and Romulo Rougemont.
\newblock {Critical point in the phase diagram of primordial quark-gluon matter
  from black hole physics}.
\newblock {\em Phys. Rev. D}, 96(9):096026, 2017.

\bibitem{Rougemont:2017tlu}
Romulo Rougemont, Renato Critelli, Jacquelyn Noronha-Hostler, Jorge Noronha,
  and Claudia Ratti.
\newblock {Dynamical versus equilibrium properties of the QCD phase transition:
  A holographic perspective}.
\newblock {\em Phys. Rev. D}, 96(1):014032, 2017.

\bibitem{Rougemont:2023gfz}
Romulo Rougemont, Joaquin Grefa, Mauricio Hippert, Jorge Noronha, Jacquelyn
  Noronha-Hostler, Israel Portillo, and Claudia Ratti.
\newblock {Hot QCD phase diagram from holographic
  Einstein{\textendash}Maxwell{\textendash}Dilaton models}.
\newblock {\em Prog. Part. Nucl. Phys.}, 135:104093, 2024.

\bibitem{Mahapatra:2018gig}
Subhash Mahapatra and Pratim Roy.
\newblock {On the time dependence of holographic complexity in a dynamical
  Einstein-dilaton model}.
\newblock {\em JHEP}, 11:138, 2018.

\bibitem{He:2013qq}
Song He, Shang-Yu Wu, Yi~Yang, and Pei-Hung Yuan.
\newblock {Phase Structure in a Dynamical Soft-Wall Holographic QCD Model}.
\newblock {\em JHEP}, 04:093, 2013.

\bibitem{Arefeva:2018hyo}
Irina Aref'eva and Kristina Rannu.
\newblock {Holographic Anisotropic Background with Confinement-Deconfinement
  Phase Transition}.
\newblock {\em JHEP}, 05:206, 2018.

\bibitem{Arefeva:2018cli}
Irina Aref'eva, Kristina Rannu, and Pavel Slepov.
\newblock {Orientation Dependence of Confinement-Deconfinement Phase Transition
  in Anisotropic Media}.
\newblock {\em Phys. Lett. B}, 792:470--475, 2019.

\bibitem{Dudal:2021jav}
D.~Dudal, A.~Hajilou, and S.~Mahapatra.
\newblock {A quenched 2-flavour
  Einstein{\textendash}Maxwell{\textendash}Dilaton gauge-gravity model}.
\newblock {\em Eur. Phys. J. A}, 57(4):142, 2021.

\bibitem{Alanen:2009xs}
J.~Alanen, K.~Kajantie, and V.~Suur-Uski.
\newblock {A gauge/gravity duality model for gauge theory thermodynamics}.
\newblock {\em Phys. Rev. D}, 80:126008, 2009.

\bibitem{Cai:2012xh}
Rong-Gen Cai, Song He, and Danning Li.
\newblock {A hQCD model and its phase diagram in Einstein-Maxwell-Dilaton
  system}.
\newblock {\em JHEP}, 03:033, 2012.

\bibitem{Toniato:2025gts}
Bruno Toniato, David Dudal, Subhash Mahapatra, Roldao da~Rocha, and
  Siddhi~Swarupa Jena.
\newblock {Holographic QCD model for heavy and exotic mesons at finite density:
  A self-consistent dynamical approach}.
\newblock {\em Phys. Rev. D}, 111(12):126021, 2025.

\bibitem{Balasubramanian:1999re}
Vijay Balasubramanian and Per Kraus.
\newblock {A Stress tensor for Anti-de Sitter gravity}.
\newblock {\em Commun. Math. Phys.}, 208:413--428, 1999.

\bibitem{Kim:2016dik}
Bom~Soo Kim.
\newblock {Holographic Renormalization of Einstein-Maxwell-Dilaton Theories}.
\newblock {\em JHEP}, 11:044, 2016.

\bibitem{PhysRevD.15.2752}
G.~W. Gibbons and S.~W. Hawking.
\newblock Action integrals and partition functions in quantum gravity.
\newblock {\em Phys. Rev. D}, 15:2752--2756, May 1977.

\bibitem{Kraus:1999di}
Per Kraus, Finn Larsen, and Ruud Siebelink.
\newblock {The gravitational action in asymptotically AdS and flat
  space-times}.
\newblock {\em Nucl. Phys. B}, 563:259--278, 1999.

\bibitem{Brown:1992br}
J.~David Brown and James~W. York, Jr.
\newblock {Quasilocal energy and conserved charges derived from the
  gravitational action}.
\newblock {\em Phys. Rev. D}, 47:1407--1419, 1993.

\bibitem{Anabalon:2014fla}
Andres Anabalon, Dumitru Astefanesei, and Cristian Martinez.
\newblock {Mass of asymptotically anti{\textendash}de Sitter hairy spacetimes}.
\newblock {\em Phys. Rev. D}, 91(4):041501, 2015.

\bibitem{Dutta:2006vs}
Suvankar Dutta and Rajesh Gopakumar.
\newblock {On Euclidean and Noetherian entropies in AdS space}.
\newblock {\em Phys. Rev. D}, 74:044007, 2006.

\bibitem{Arefeva:2020byn}
Irina~Ya. Aref'eva, Kristina Rannu, and Pavel Slepov.
\newblock {Holographic anisotropic model for light quarks with
  confinement-deconfinement phase transition}.
\newblock {\em JHEP}, 06:090, 2021.

\bibitem{Mahapatra:2020wym}
Subhash Mahapatra, Supragyan Priyadarshinee, Gosala~Narasimha Reddy, and
  Bhaskar Shukla.
\newblock {Exact topological charged hairy black holes in AdS Space in
  $D$-dimensions}.
\newblock {\em Phys. Rev. D}, 102(2):024042, 2020.

\bibitem{Priyadarshinee:2021rch}
Supragyan Priyadarshinee, Subhash Mahapatra, and Indrani Banerjee.
\newblock {Analytic topological hairy dyonic black holes and thermodynamics}.
\newblock {\em Phys. Rev. D}, 104(8):084023, 2021.

\bibitem{Breitenlohner:1982jf}
Peter Breitenlohner and Daniel~Z. Freedman.
\newblock {Stability in Gauged Extended Supergravity}.
\newblock {\em Annals Phys.}, 144:249, 1982.

\bibitem{Gubser:2000nd}
Steven~S. Gubser.
\newblock {Curvature singularities: The Good, the bad, and the naked}.
\newblock {\em Adv. Theor. Math. Phys.}, 4:679--745, 2000.

\bibitem{Liu:2013gja}
Hai-Shan Liu and H.~L{\"u}.
\newblock {Scalar Charges in Asymptotic AdS Geometries}.
\newblock {\em Phys. Lett. B}, 730:267--270, 2014.

\bibitem{Lu:2014maa}
H.~Lu, C.~N. Pope, and Qiang Wen.
\newblock {Thermodynamics of AdS Black Holes in Einstein-Scalar Gravity}.
\newblock {\em JHEP}, 03:165, 2015.

\end{thebibliography}
\bibliographystyle{unsrt}

\end{document}